\documentclass[authoryear,preprint,12pt,a4paper]{elsarticle}

\usepackage[T1]{fontenc}
\usepackage[utf8]{inputenc}
\usepackage{amsmath,amssymb}
\usepackage{booktabs,array,tabularx}
\usepackage{graphicx}

\usepackage{float}
\usepackage{enumitem}
\setlist{nosep,leftmargin=*}
\usepackage{geometry}
\PassOptionsToPackage{hyphens}{url}
\usepackage[colorlinks=true,citecolor=black,linkcolor=black,urlcolor=blue]{hyperref}
\usepackage{lineno}
\biboptions{authoryear,round}
\newcommand{\norm}[1]{\left\lVert#1\right\rVert}

\journal{Ocean Engineering}

\begin{document}
\begin{frontmatter}
\title{COLREGs-aware Event-triggered Planning for Collision Avoidance and Route Recovery of Maritime Autonomous Surface Ships}
\author[enidh]{Miguel Pedro Silva\corref{cor1}\fnref{fn1}}
\ead{miguelsilva@enautica.pt}
\affiliation[enidh]{organization={Marine Engineering Department,\\Escola Superior N\'autica Infante D. Henrique - ENIDH},
  city={\\Pa\c{c}o de Arcos}, country={Portugal}}
\cortext[cor1]{Corresponding author.}
\fntext[fn1]{ORCID: \href{https://orcid.org/0000-0001-7284-4315}{0000-0001-7284-4315}.}

\begin{abstract}
Maritime collision avoidance requires coordinated planning, control, and route recovery under maneuvering constraints and changing traffic. This paper presents CREST---COLREGs-aware Risk-based Event-triggered Ship Trajectory planning---which separates offline model and controller preparation from online monitoring, asynchronous planning, and execution. Dimensionless maneuver templates and piecewise-affine models support bounded geometry--speed searches, while common $H_\infty$ feedback and integral line-of-sight guidance track accepted references. Hazard detection, unexpected target motion, or predicted clearance loss triggers replanning while feedback continues. Encounter policies, maneuver commitment, physical release conditions, and current-state activation checks coordinate avoidance and recovery. Critical clearance has priority, with collision-clearance fallback and finite continuations when complete maneuvers cannot be accepted. CREST+ adds planning and handoff allowances, controlled-response admission, forecast-validity checks, and protected successor search.

Nonlinear MMG simulations of a KVLCC2 tanker compare CREST with modified velocity obstacles and MMG-based model predictive control through canonical encounters, paired scenarios, ablations, and robustness tests. CREST offers conditional travel-time benefits with smaller clearance reserves. CREST+ improves observed clearance and completion, with greater route deviations and planning effort. Remaining target-turn failures motivate broader maneuver families and uncertainty-aware prediction, supporting further development of event-driven avoidance and recovery.
\end{abstract}

\end{frontmatter}


\section{Introduction}
Collision avoidance requires departure, passage, and route recovery within turning and braking limits. Coupled geometry, speed, actuators, sway, and yaw complicate tracking; delaying one encounter can create another. COLREG obligations depend on relative motion, vessel status, visibility, and circumstances \citep{imoCOLREG}. Collision-free execution does not establish compliance \citep{Wrobel2022COLREGVagueness,Chang2024COLREGMASS}. Here, COLREGs-aware denotes encounter policies and behavioral checks; numerical thresholds and domains are design choices, not comprehensive legal interpretations.

Velocity obstacles, predictive control, hybrid navigation, event-triggered planning, and motion libraries provide complementary tools \citep{fiorini1998,zhao2022,eriksen2020,bae2023,li2024,FrazzoliDahlehFeron2005,HuangYangDuChenWen2024}. Time-consistent planning and dynamic classification address changing encounter timing and labels \citep{sanguino2026,sabatino2026}. CREST coordinates these mechanisms with physical release and recovery, retaining viable maneuvers when hazard rankings change. Expanding the maneuver family and improving search efficiency could help resolve challenging encounters in which the current bounded search does not find an acceptable successor.

This work contribution combines persistent hazard identity and encounter obligations; dimensionless geometry with reachable speed laws and timed clearance; and asynchronous planning with current-state activation, regional feedforward, and common feedback. Reference, piecewise-affine (PWA) response, and nonlinear Maneuvering Modeling Group (MMG) execution remain distinct. The proposed CREST+ extension additionally reserves clearance for planning and handoff, checks controlled PWA forecasts and their validity, and protects continuation-search opportunities. Offline models and established control methods support this coordination rather than constitute separate novelty claims.

A full-scale KVLCC2 tanker ($L_{pp}=320$~m) is assessed through five canonical encounters, 30 paired multi-hazard scenes comparing CREST, modified velocity obstacles (MVO), and MMG-MPC, a 90-run ablation, and 270 robustness runs. Study~5 adds 90 CREST+ executions under the same nominal, $\pm10\%$ execution-model variation, and $10^\circ$ unexpected-target-turn conditions, paired with the original CREST robustness records. It retains every outcome and compares only CREST with CREST+. Both algorithms used the same scene definitions, perturbations, vessel parameters, feedback controller, MATLAB version, and computing platform. These matched conditions support a direct comparison of the planning changes CREST+ introduces.

CREST+ completes all nominal and mismatch missions and reduces observed critical-clearance losses, at the cost of larger route excursions and planning workload. Two target-turn collisions remain; improved reserve does not establish guaranteed safety.

Section~\ref{sec:architecture_overview} introduces the CREST architecture and its relation to existing methods. Section~\ref{sec:modeling} defines the navigation problem, physical constraints, and dimensionless vessel models. Section~\ref{sec:planning} describes hazard monitoring, encounter-specific maneuver templates, event-triggered planning, fallback policies, and the CREST+ extension. Section~\ref{sec:speed_assignment} explains speed assignment and how to construct dynamically feasible references. Section~\ref{sec:control} presents the common robust controller, ILOS guidance, preview, and route-recovery mechanisms. Section~\ref{sec:numerical} reports the benchmark comparisons, ablation experiments, robustness tests, and evaluation of CREST+ against the original CREST. Finally, Section~\ref{sec:conclusions} summarizes the findings and identifies directions for further development.

\section{CREST architecture and relation to existing methods}
\label{sec:architecture_overview}

\subsection{Offline design and online execution}
\begin{figure}[!tbp]
\centering
\includegraphics[width=\linewidth]{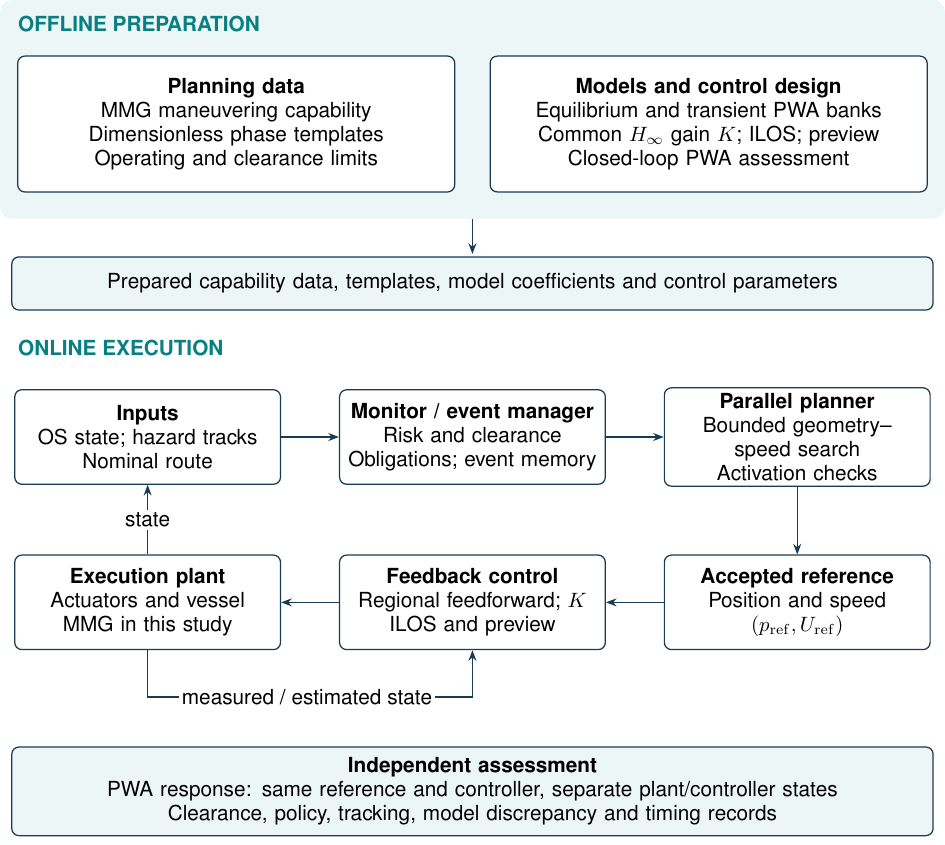}
\caption{CREST module overview: offline preparation, online planning and feedback execution, and independent PWA assessment.}
\label{fig:architecture}
\end{figure}

Figs.~\ref{fig:architecture} and~\ref{fig:hybrid_automaton} show modules, data flow, states, and guards shared by both planners. Section~\ref{sec:crest_reserve_extension} specifies the variant's additional reserve checks, event guard, and continuation-search allocation.

Offline preparation supplies maneuvering limits, dimensionless templates, equilibrium models for regional feedforward/common-gain synthesis, and transient PWA forecasts. Integral line-of-sight (ILOS) guidance and preview complete the controller; Section~\ref{sec:offline_identification} describes alternative experimental identification.

Simulation supplies own ship (OS) state, hazard tracks, and waypoints. Monitoring updates reserve and clearance while event memory retains identity, obligations, commitment, and release. New threats, changed forecasts, or lost viability trigger parallel asynchronous search; updated-state checks precede activation while feedback tracks the incumbent. Regional feedforward changes neither reset physical states nor switch the common gain. Independent PWA plant/controller states assess approximation and tracking against MMG; clearance, violations, tracking, and computation are recorded separately.

\subsection{Hierarchical hybrid-automaton representation}
\label{sec:hybrid_automaton}
\begin{figure}[!tbp]
\centering
\includegraphics[width=\linewidth,height=0.90\textheight,keepaspectratio]{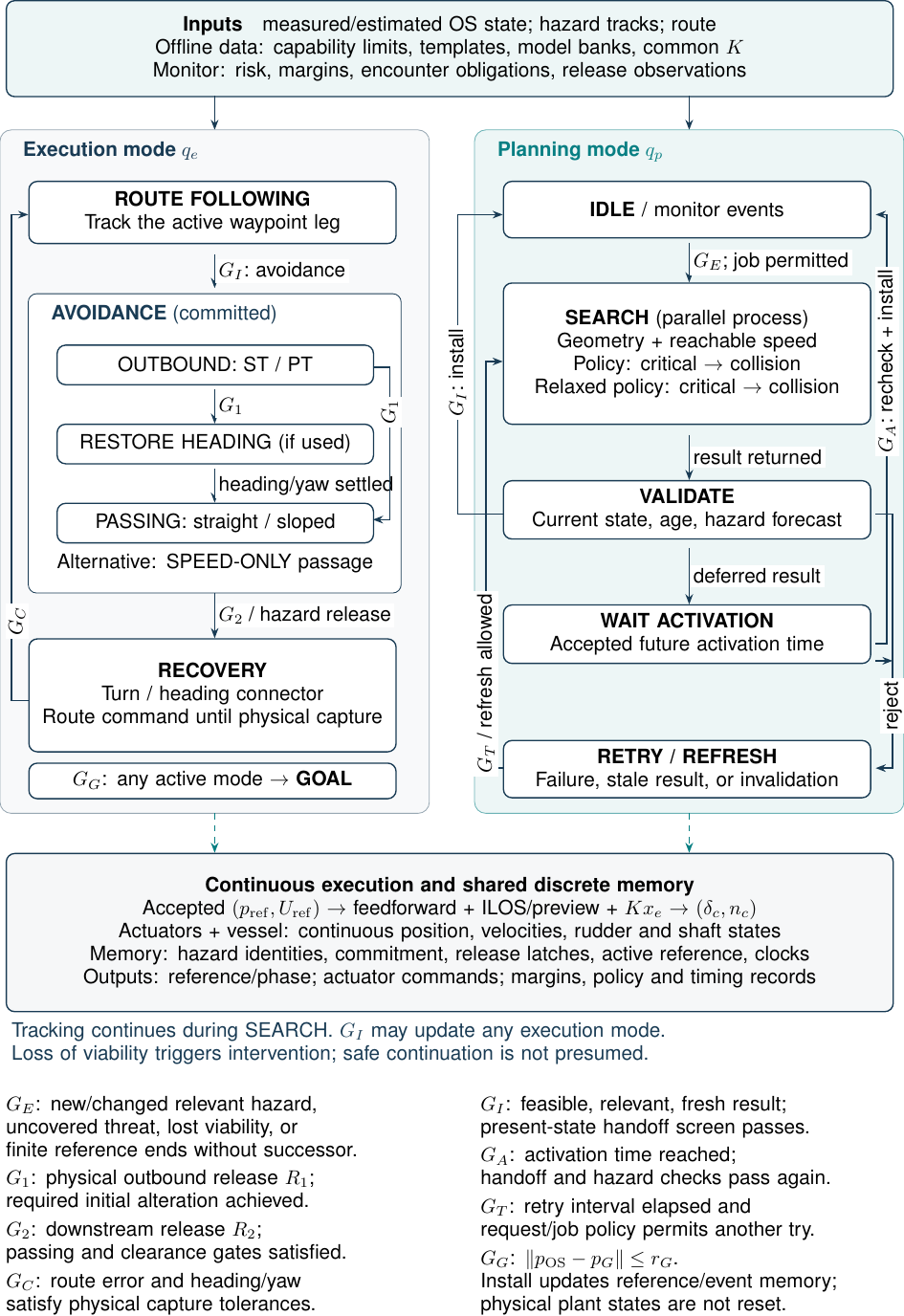}
\caption{Hybrid-automaton representation of CREST, showing event-triggered planning, maneuver execution, transition guards, and feedback control.}
\label{fig:hybrid_automaton}
\end{figure}

Fig.~\ref{fig:hybrid_automaton} represents the implemented supervisor as a hierarchical hybrid automaton with concurrent execution and planning components.

Its continuous state contains OS position, heading, body velocities, actuator states, and controller integrals. Its discrete state combines the execution mode $q_e$,
planning mode $q_p$, active reference, hazard identities,
and memory of the selected avoidance maneuver and
satisfied release conditions. Maneuver commitment
preserves the selected passing side and encounter
context while the maneuver remains viable, avoiding
unnecessary switching between competing alternatives. Continuous OS and actuator dynamics evolve between sampled supervisory decisions; guards are evaluated from measured or estimated states, and forecasts govern transitions.

Execution transitions among route following, avoidance,
and recovery, and enters a terminal goal-attainment
state when the arrival condition is satisfied. Avoidance comprises outbound, optional heading-restoration, and passing substates; speed-only responses bypass lateral departure. Physical guards $G_1,G_2$ implement releases $R_1,R_2$. Recovery connects to the route until capture guard $G_C$ is met; waypoint guard $G_G$ terminates the simulated leg. Ordinary phase progress need not trigger planning.

The concurrent planner moves through bounded search, validation, installation/deferred activation, or retry. Event guard $G_E$ includes changed or uncovered threats, lost viability, and finite-command completion without a successor. Installation updates reference/event memory while preserving physical states and latched release observations. Monitoring and control continue independently; invalid incumbents are explicitly flagged. CREST+ adds the reserve-loss guard in Section~\ref{sec:crest_reserve_extension}. This semantic representation is not a formal stability, reachability, or safety proof. ST and PT denote starboard and port turns.

\subsection{Relation to planning, control, and verification research}
Scenario-based MPC can consider several decision steps \citep{HagenKufoalorJohansenBrekke2022}; the present MMG-MPC holds one candidate speed/heading-offset behavior over its horizon and repeats selection at each update. Layered avoidance, event-triggered prediction, and motion primitives are established \citep{eriksen2020,bae2023,li2024,FrazzoliDahlehFeron2005}. CREST links these mechanisms to persistent commitments, timed checks, release, and recovery. Restricted templates may omit feasible maneuvers, and a common gain does not establish stability of the complete switched nonlinear system.

Formal rule specifications \citep{austel2026} and intention-aware monitoring \citep{wetzig2026} motivate connecting each hazard's obligation to its observed execution. Adversarial geometric testing \citep{benlahbib2026} could explore clearance and decision boundaries; this remains future work. Full-scale predictive-control experiments \citep{eriksen2019} demonstrate the value of vessel trials, which are also needed beyond the present MMG assessment.

\subsection{Comparison algorithms}
MVO tests whether coordinated maneuver planning and recovery improve on direct velocity selection with maneuverability screening. MMG-MPC provides a repeated nonlinear-prediction benchmark for assessing the outcomes and computational demands of event-triggered planning. Velocity-obstacle methods reject collision-inducing velocities \citep{fiorini1998}, with maritime extensions addressing maneuverability and encounter restrictions \citep{zhao2022}. Predictive alternatives assess future vessel motion \citep{JohansenPerezCristofaro2016,eriksen2019}.

The implemented MVO adds a capability-based kinematic transition screen. MMG-MPC evaluates finite speed/heading-offset behaviors, applies the first command, and repeats selection from the updated state. These adaptations share the simulation/assessment framework but do not reproduce every component of the cited methods. Models, controllers, and coordination policies also differ; comparisons characterize complete configured systems rather than isolate architectural layering. Section~\ref{sec:baseline_implementation} specifies parameters.

MMG-MPC has a simpler supervisory decision structure: each update predicts a finite behavior bank, and fallback reuses these predictions under successive clearance and policy filters. CREST and CREST+ instead coordinate planning events, maneuver commitments, release conditions, finite continuations, and current-state activation checks (Fig.~\ref{fig:fallback_structure}). This additional logic allows an accepted maneuver to continue between planning events. Structural simplicity and computational cost are distinct: MMG-MPC repeats nonlinear predictions, whereas CREST and CREST+ combine foreground monitoring and feedback with asynchronous planning. Computational performance must distinguish the time
required for each foreground execution cycle from
the workload of the background planner. The latter
is described by the number of planning jobs and the
elapsed time from job submission to completion.
Planning proceeds while monitoring and control
continue, so its elapsed time overlaps execution.
It also includes waiting and operating-system
scheduling delays, rather than measuring only the
processor time used for computation. Consequently,
short foreground cycles do not necessarily imply
lower overall computational cost. Study~5 compares
CREST+ directly with CREST to assess the benefits
of the additional safeguards and their associated
planning workload.

The present implementation runs on a general-purpose
operating system and does not provide hard real-time
guarantees. The reported timings therefore characterize
performance under the tested conditions. A hard
real-time platform could provide a predictable
execution, but guaranteed deadline compliance would
also require worst-case execution-time bounds and
schedulability analysis. Such a deployment should
protect monitoring and control deadlines while
assigning a separate computational budget to
asynchronous planning.

\section{Problem formulation and dimensionless modeling}
\label{sec:modeling}
\subsection{Coordinates, mission, and assumptions}
The OS moves in a horizontal plane with position $p=[N,E]^\top$, heading $\psi$, the body-fixed surge and sway velocities $u$ and $v$,
respectively, and yaw rate $r$. The convention $\psi=0$ points east, with positive heading rotation toward north. Port alterations have a positive sign and starboard alterations a negative sign. The kinematics are
\begin{equation}
 \dot N=u\sin\psi+v\cos\psi,\quad
 \dot E=u\cos\psi-v\sin\psi,\quad \dot\psi=r.
 \label{eq:kinematics}
\end{equation}
Scheduling uses resultant speed $U=\sqrt{u^2+v^2}$, including sway. Baseline targets maintain prescribed speed/heading; unexpected maneuvers are tested separately.

For arc-length-parameterized route $p_R(s)$, the local tangent heading $\gamma_R(s)$ defines
\[
t_R=dp_R/ds=[\sin\gamma_R,\cos\gamma_R]^\top,\qquad
n_R=[\cos\gamma_R,-\sin\gamma_R]^\top,
\quad e_R=n_R(s_R)^\top[p-p_R(s_R)].
\]
Positive $e_R$ points to port. The closest-point station $s_R$ is selected consistently with active segment and previous progress where projection is ambiguous; waypoint corners use the active tangent. Avoidance changes the active path; recovery seeks $e_R\to0$ and course tangency. Heading and course coincide only when lateral drift
is negligible; otherwise, the ship may point at an
angle to the route while moving along it, so heading
and course alignment are assessed separately.

With next waypoint $p_G=p_R(s_G)$ and capture radius $r_G>0$, arrival is
\begin{equation}
\norm{p(t_f)-p_G}\leq r_G.
\label{eq:goal}
\end{equation}
The simulations use $r_G=0.5L_{pp}$. Center entry into this disk requires neither docking nor zero speed; terminal cross-track, course, and any required heading alignment remain separate measures.

\subsection{Nonlinear plant and actuator dynamics}
The simulated vessel uses a three-degree-of-freedom MMG model. In compact notation, the planar maneuvering dynamics are
\begin{equation}
 M\dot\nu+C(\nu)\nu
 =\tau_H(\nu)+\tau_P(\nu,n)+\tau_R(\nu,n,\delta),
 \qquad \nu=[u,v,r]^\top .
 \label{eq:mmg}
\end{equation}
Here $M$ includes rigid-body inertia and added mass, and $C(\nu)\nu$ collects Coriolis/centripetal terms under the adopted decomposition. Hull, propeller, and rudder generalized forces/moments are $\tau_H,\tau_P,\tau_R$; $n$ is shaft rotation rate and $\delta$ rudder angle. The vector $\dot\nu$ contains surge/sway accelerations and yaw acceleration. The MMG formulation follows \citet{yasukawa2015}.

The controller requests rudder angle $\delta_c$ and propeller
shaft rotational speed $n_c$. Each actuator is represented
by first-order dynamics with amplitude and rate limits:
\begin{equation}
 \dot a=\operatorname{sat}_{\dot a_{\max}}
 \left(\frac{\operatorname{sat}_{[a_{\min},a_{\max}]}(a_c)-a}{T_a}\right),
 \quad a\in\{\delta,n\}.
 \label{eq:actuator}
\end{equation}
Here $a$ is actual rudder angle or shaft rate, $a_c$ its request, $T_a>0$ its lag constant, and $[a_{\min},a_{\max}]$ and $\dot a_{\max}$ its amplitude and rate bounds. Each actuator has its own parameters. The inner saturation limits the requested actuator position or speed, while the outer symmetric saturation limits $\dot a$. These constraints are enforced explicitly by the actuator model, independently of PWA partitioning.

\subsection{Normalization and PWA construction}

CREST uses two complementary PWA model banks of
the same vessel. The equilibrium bank supports
controller design and local control calculations;
the transient bank propagates the PWA plant response
during acceleration, braking, and turning. Both
use common dimensionless scales and the same
feedback matrix $K$.

\paragraph{Common normalization}
The reference scales $L_0=L_{pp}$,
$U_0=U_{\rm ref}>0$, and $T_0=L_0/U_0$ provide
a common representation for modeling, maneuver
geometry, and control. Here, $L_{pp}$ is the length
between perpendiculars, and $T_0$ is the time
required to travel that length at the reference
speed. Define
\begin{equation}
 p^*=p/L_0,\quad t^*=t/T_0,\quad U^*=U/U_0,\quad
 r^*=rT_0,\quad \kappa^*=L_0\kappa,\quad n^*=n/n_{\max}.
 \label{eq:scaling}
\end{equation}
Here, $\kappa(s)=d\gamma(s)/ds$ is the signed
path curvature, $s$ is arc length, and $\gamma(s)$
is the local tangent heading. For nonzero curvature,
$|\kappa|$ is the reciprocal of the local turning
radius; straight segments have $\kappa=0$.
Angles remain in radians. With consistent units,
$\omega=2\pi n$ gives
$n^*=\omega/\omega_{\max}$.

Fixed scales permit consistent model, geometry, control, error, and clearance quantities across validated speeds. Changing $U_{\rm ref}$ requires their consistent transformation. Normalization does not establish performance or transfer between vessels; the complementary model-transfer identification study of \citet{WangSkulstadKanazawaLiZhang2023} reinforces the need for vessel-specific validation.

\paragraph{Equilibrium bank for controller design}
Local steady-motion models are indexed by $\rho=(U^*,\kappa^*)$. Speed and curvature characterize propulsion and turning demand; For steady motion with constant sideslip, the yaw
rate satisfies $r=U\kappa$, where $U$ is the vessel
speed and $\kappa$ is the signed path curvature. Equilibrium velocities, rudder angle, and shaft speed are derived for each feasible pair, rather than independently scheduled.

In the implementation evaluated in
Section~\ref{sec:numerical}, the bank contains
$N_{\rm seed}=121$ design points. Neighboring cells
are merged only when their union is rectangular and
the normalized feature diameter of their coefficients
and operating-point data remains within the prescribed
tolerance, yielding $N_{\rm reg}=52$ partitions.
Offline $H_\infty$ synthesis uses all 121 design models
to obtain a single feedback matrix $K$. During
execution, the reference speed and curvature select
the partition used for local coefficients and
feedforward, while measured-state errors drive the
same common feedback gain.

\paragraph{Transient bank for PWA plant propagation}
Equilibrium scheduling cannot distinguish transient actuator departures that produce different accelerations at the same speed/turning state. The propagation bank therefore uses

\begin{equation}
 \eta=(U^*,\kappa_{\rm act}^*,\delta,n^*),\qquad
 \kappa_{\rm act}^*=\frac{rL_{pp}}{U}.
 \label{eq:pwa_schedule}
\end{equation}
Here, $\delta$ and $n$ are actual actuator states.
The quantity $\kappa_{\rm act}=r/U$ characterizes
the instantaneous turning state for model
selection; it need not equal reference-path
curvature during tracking transients.

At offline expansion point $i$, the local affine
approximation is
\begin{equation}
 \frac{dz^*}{dt^*}=f_i+A_i(z^*-z_i^*)+B_i(a^*-a_i^*),
 \label{eq:pwa}
\end{equation}
where $z^*=[u^*,v^*,r^*]^\top$,
$a^*=[\delta,n^*]^\top$, and
$u^*=u/U_0$, $v^*=v/U_0$.
The vectors $z_i^*,a_i^*$ specify the expansion
point; $A_i,B_i$ are local derivatives of the
nonlinear MMG dynamics, and $f_i$ is the
dimensionless state derivative at that point.
Because the expansion point need not be an
equilibrium, $f_i$ represents physical
acceleration and is retained explicitly.

Expansion-point sideslip comes from the equilibrium bank; sway deviations remain affine. Actual actuator scheduling limits extrapolation and supports PWA propagation/forecasts without adding gains or replacing measured-state feedback.

In the presented implementation, the initial grid comprises 11 speed, 11 curvature,
15 rudder, and 21 shaft intervals, giving
$N_{\rm cell}=38{,}115$. Its domain is
$0.1\leq U^*\leq1.12$,
$|\kappa_{\rm act}^*|\leq0.55$,
$|\delta|\leq35^\circ$, and
$0\leq n^*\leq1$.
The shaft grid separates the stopped-propeller
MMG branch from 20 rotating intervals.
Coverage below the operating floor $U^*=0.35$
allows the model to represent speed-floor
violations and subsequent recovery; it does
not make those conditions admissible for planning.

\paragraph{Transient-bank merging and scope}
Adjacent rectangular groups are merged using
a constituent-count-weighted average of their
affine coefficients. Each proposed merged model
is compared with every original constituent
model, preventing successive merges from
accumulating unchecked approximation error.

Let $w=[(z^*)^\top,(a^*)^\top]^\top$ and let
$|w-w_c|\leq w_r$ enclose a constituent cell.
The additional componentwise derivative error
introduced by merging satisfies
\begin{equation}
 |\Delta Jw+\Delta c|
 \leq |\Delta Jw_c+\Delta c|+|\Delta J|w_r.
 \label{eq:pwa_merge_bound}
\end{equation}
Here, $\Delta J$ and $\Delta c$ are differences
between the proposed merged affine map and the
original constituent map; absolute values are
componentwise. The enclosure covers each cell's
scheduling ranges and $|\beta|\leq0.3$~rad,
where $\beta=\operatorname{atan2}(v,u)$.
After dimensional conversion, the accepted error
bounds are $10^{-3}$~m/s$^2$ for surge and sway
acceleration and $5\times10^{-6}$~rad/s$^2$
for yaw acceleration. Stopped and rotating
propeller groups remain separate.

The procedure yields
$N_{\rm plant}=13{,}621$ transient partitions,
a 64.3\% reduction from the initial grid.
A direct cell-to-partition map selects the
stored coefficients during propagation.
The merging bound limits additional error
relative to the original affine bank; it does
not bound total MMG approximation error or
accumulated trajectory error. Independent
response validation therefore remains necessary.

Partition transitions preserve vessel/actuator states but need not give continuous vector fields. The unchanged gain $K$ has no additional guarantee over every transient partition.

\subsection{Offline identification as an alternative approach to PWA model construction}
\label{sec:offline_identification}

The present banks locally approximate MMG equations. For real vessels, synchronized actual rudder/shaft states and measured or estimated surge, sway, and yaw could support offline hybrid-system identification \citep{paoletti2007identification} or bounded-error methods \citep{bemporad2005identification}. Identified-model predictive-control experiments on another vessel support this approach \citep{sanches2026}.

Trials must excite the intended operating domain. Replacing the banks requires reassessing equilibrium data, feedforward, common feedback, partition uncertainty, and capability tables for turning, braking, and speed constraints. This preserves the offline--online architecture; it neither introduces online adaptation nor establishes unchanged tracking performance without validation.

\section{Event-triggered maneuver planning}
\label{sec:planning}
This section describes how CREST assesses hazards,
triggers planning, constructs encounter-specific
maneuvers, and selects and activates acceptable
references, including fallback actions when the
preferred maneuver cannot be accepted. Section~\ref{sec:crest_reserve_extension} defines the proposed CREST+ extension, evaluated directly against CREST in Study~5.

\subsection{Planning requests and trajectory ownership}
A planning event-triggered request contains the encounter snapshot, active hazards, obligations, and maneuver-phase history. Installation requires current relevance and activation consistency; feedback retains the incumbent during asynchronous search.

The reference $p_{\mathrm{ref}}(t),U_{\mathrm{ref}}(t)$ specifies requested motion, prepared offline for design or online for execution. The independent closed-loop $p_{\mathrm{PWA}}(t)$ supports design and model assessment, whereas $p_{\mathrm{MMG}}(t)$ represents simulated execution; physical deployment uses measured or estimated OS states. Both loops share the feedback matrix and control implementation but retain separate plant and feedforward controller states. Online, equilibrium coefficients and operating-point data support feedforward, the transient bank supports forecasts, and $K$ acts on measured-state tracking errors.

\subsection{Maneuvering-reserve risk and event definition}
For hazard $h$, $D_h$ and $T_h$ denote, respectively,
the predicted OS travel distance along the monitored
continuation and the time remaining until the
predicted critical margin first satisfies
$m_{\mathrm{critical},h}\leq b_R$.
Both quantities are measured from the current OS
state. The parameter $b_R\geq0$ specifies a
risk-monitoring buffer outside the physical
critical-domain boundary
$m_{\mathrm{critical},h}=0$.
If no threshold crossing is predicted within the
monitoring horizon, both quantities are set to
$+\infty$.

For each initial speed $U_j$ and turning direction
$\sigma\in\{\mathrm{ST},\mathrm{PT}\}$, offline
maximum-rudder MMG tests, including actuator limits,
measure the path length $P_D(U_j,\sigma)$ and elapsed
time $P_T(U_j,\sigma)$ required to complete a
$90^\circ$ turn. Independent reference minima are
\[
P_D^{\min}=\min_{U_j,\sigma}P_D(U_j,\sigma),\qquad
P_T^{\min}=\min_{U_j,\sigma}P_T(U_j,\sigma).
\]
They may come from different operating conditions. The risk index is
\begin{equation}
 R_h=\max\left(\frac{P_D^{\min}}{D_h},\frac{P_T^{\min}}{T_h}\right).
 \label{eq:risk}
\end{equation}
Nonpositive resources indicate exhausted reserve; infinite positive availability contributes zero. Minimum-capability reference requirements indicate urgency, not collision probability or conservative feasibility of the selected maneuver.

An upward crossing $R_h(t_{k-1})<R_{\rm ACTION}$, $R_h(t_k)\geq R_{\rm ACTION}$ triggers planning; a newly assessed hazard already above threshold is considered immediately. Continued exceedance alone creates no new event. With decreasing resources, a lower $R_{\rm ACTION}<1$ initiates earlier, potentially providing braking/search time, but changed timing/topology can alter other conflicts. Uncovered hazards, changed forecasts/obligations, lost viability, and failed-search retries can also request planning. Only an accepted, activation-consistent result replaces the reference.

\subsection{Hazard sets and event-triggered replanning}
\label{sec:hazard_sets}
Persistent physical identifiers distinguish observed hazards $\mathcal H_{\rm obs}(t)$, action-required hazards $\mathcal H_{\rm req}(t)\subseteq\mathcal H_{\rm obs}(t)$, and those assessed by accepted plan $\pi$, denoted $\mathcal H_\pi$. These sets can overlap. Observation alone requires no action; required membership follows risk, encounter obligations, and predicted execution. Plan coverage records assessed scope rather than continuing safety.

Physical passing/clearance guards define released members $\mathcal H_{\rm rel}(t;\pi)\subseteq\mathcal H_\pi$. Unreleased baseline members are
\begin{equation}
\mathcal H_{\rm rem}(t;\pi)
=\mathcal H_\pi\setminus\mathcal H_{\rm rel}(t;\pi).
\label{eq:remaining_hazards}
\end{equation}
Loss of observation is not release, and released hazards remain monitored against re-entry. Newly required coverage is
\begin{equation}
\mathcal H_{\rm new}(t;\pi)
=\mathcal H_{\rm req}(t)\setminus\mathcal H_\pi
\label{eq:new_required_hazards}
\end{equation}
``New'' means absent from the plan's assessed scope, not necessarily newly detected. Replanning can also follow changed motion/obligations or lost viability of an already covered hazard; empty $\mathcal H_{\rm new}$ does not certify the incumbent.

Monitoring prioritizes current collision violations, then critical violations, then forecast/risk threats. Within a category, descending normalized urgency $\Gamma_h=R_h/R_{{\rm ACTION},h}$ precedes smaller available time, predicted critical margin, time to critical entry, and TCPA. Hysteresis retains the controlling hazard unless a challenger exceeds configured urgency/time/clearance advantages. This prioritization does not remove other hazards from acceptance checks.

A changed controlling hazard or baseline release alone need not restart a viable maneuver. If no sampled speed is collision-safe, the limiting hazard stays associated with the unresolved event. Repeated observations are not new crossing events, although bounded retries remain possible.

\subsection{Maneuver phase templates and release conditions}
\label{sec:maneuver_templates}

Five encounter templates cover static obstacles, head-on traffic, starboard crossing, nonresponding port-side targets, and overtaking. Geometry uses dimensionless route coordinates $\ell^*=\ell/L_0$, $e^*=e/L_0$, and $L^*=L/L_0$, where $L_0=L_{pp}$ is the OS length between perpendiculars. Release and clearance distances use the same normalization. Online selection of lateral displacement, turn/passing length, and speed defines the dimensional reference used for execution.

\paragraph{Geometric primitives and quintic transitions}
Turning and route-recovery segments are constructed using
quintic polynomials in local route coordinates. Let
$\ell^*\in[0,L^*]$ denote the dimensionless longitudinal
coordinate over a segment, and let $e^*(\ell^*)$ denote
its dimensionless lateral offset from the nominal route.
The general form is
\begin{equation}
 e^*(\ell^*)=\sum_{k=0}^{5}a_k^*(\ell^*)^k.
 \label{eq:quintic_template}
\end{equation}
The six coefficients prescribe offset, slope, and second derivative at both endpoints, smoothly connecting adjacent segments. Path heading and curvature account for the underlying route.

For a lateral transition with zero endpoint slopes and
second derivatives, the polynomial reduces to
\begin{equation}
 \begin{aligned}
 e^*(\ell^*)&=e_0^*+(e_1^*-e_0^*)S(\xi),\\
 S(\xi)&=10\xi^3-15\xi^4+6\xi^5,
 \qquad \xi=\frac{\ell^*}{L^*}.
 \end{aligned}
 \label{eq:sigmoid_template}
\end{equation}
Here $e_0^*,e_1^*$ are endpoint offsets and $\xi$ is normalized longitudinal progress. $S$ gives zero endpoint slope and second derivative; the general quintic admits nonzero slopes for sloped passage. Outward displacement provides clearance, while $e_1^*=0$ restores the route. Applicable recovery templates mirror the outbound geometry when compatible with entry state and route. Smoothness must still be supplemented by speed and dynamic feasibility checks.

\paragraph{Phases and physical release}
Outbound action establishes the passing side. An optional opposite turn restores encounter heading; other templates retain the exit tangent or establish target-parallel passage. Passing continues until downstream clearance permits recovery to the route and its tangent. Speed-only responses alter timing without lateral departure/recovery.

$R_1$ denotes outbound clearance or passing entry; $R_2$ denotes downstream clearance permitting recovery. Fixed encounter axes and projected OS/hazard supports, normalized by $L_0$, define these guards and their trajectory release points. States are latched against numerical toggling. Elapsed phase time and instantaneous rudder sign do not establish release: anticipatory or corrective rudder can occur during geometrically straight passage.

\paragraph{Encounter-specific sequences}
\begin{enumerate}
\item \textit{Static obstacle:} an initial port or starboard maneuver up to $R_1$, followed by heading restoration, passage, and recovery after $R_2$.

\item \textit{Head-on:} an initial starboard maneuver, followed by heading restoration and passage. Recovery begins after downstream release.

\item \textit{Target crossing from starboard:} a starboard maneuver transitions directly into a sloped straight leg aligned with the turn-exit tangent, aiming to pass astern of the target. Recovery begins after downstream release.

\item \textit{Nonresponding target crossing from port:} speed adjustment while maintaining course, or a starboard maneuver followed by passage parallel to the target's course and recovery after release. Selection accounts for the encounter state and other hazards. A speed-only response requires no lateral recovery.

\item \textit{Overtaking:} lateral separation to port or starboard, followed by passage and downstream release. When clearance and maneuvering constraints permit, the OS may postpone overtaking by reducing speed and remaining astern of the target.
\end{enumerate}

These sequences describe the implemented encounter
policy. Their geometric thresholds and minimum heading
changes are design parameters rather than angles
prescribed by COLREGs. Each candidate remains subject
to dynamic, timing, and clearance checks.

As an example, for a head-on encounter, the template is parameterized by
$(A_1^*,L_1^*)$, $L_{\mathrm{pass}}^*$, and
$(A_2^*,L_2^*)$, describing the outward transition,
passing segment, and recovery transition, respectively. The parameters $(A_i^*,L_i^*)$ prescribe the lateral-offset change and longitudinal extent of each transition; together with its endpoint slope and second-derivative conditions, they determine the quintic polynomial coefficients. For a locally straight
route with port-positive cross-track error, the initial
starboard displacement satisfies
\[
 A_1^*<0,\qquad -A_1^*\geq A_{\mathrm{req}}^*,
\]
where $A_{\mathrm{req}}^*$ depends on the relative encounter
geometry, projected OS and hazard dimensions, and
the clearance margin required by the acceptance tier.
Preserving preferred critical clearance generally requires
a larger displacement than preserving physical collision
clearance alone. The selected amplitude must also satisfy
timed margin checks throughout the maneuver. 

Recovery to the route requires
\[
 A_2^*=-(e_0^*+A_1^*),
\]
where $e_0^*$ is the initial cross-track offset.
Thus, $A_2^*=-A_1^*$ when the maneuver starts on the route.
For an exact mirrored transition, $L_2^*=L_1^*$, subject
to recovery-entry compatibility. The passing length must
satisfy downstream release at $R_2$, while transition
lengths and speed assignment must jointly satisfy
maneuverability and clearance constraints.

\paragraph{Extension to multiple hazards}

In a multi-hazard encounter, the selected template
addresses the controlling physical hazard while
retaining constraints from the other relevant hazards.
Selection prioritizes current collision-domain
violations, followed by critical-clearance violations
and predicted threats. Within each priority level,
hazards are ranked by normalized urgency $\Gamma$,
with hysteresis to avoid unnecessary switching. Hazards with interacting
avoidance requirements may be grouped into a
planning cluster. This grouping coordinates the
search without replacing the individual hazards
with a fictitious target: each hazard retains its
identity, geometry, motion forecast, and applicable
encounter and release conditions.

A maneuver suitable for the controlling hazard
may create a conflict with another hazard.
Candidate assessment therefore considers the
timing of the complete proposed passage, checking
the predicted OS motion against the individual
hazard forecasts. Geometry and speed must be
selected jointly because changing either can
alter the order and clearance of successive
encounters. Cluster selection guides candidate
generation, whereas acceptance checks all hazards
required by the applicable critical-clearance or
collision-clearance tier.

Release is also assessed separately for each
physical hazard. Passing one target does not
automatically permit recovery toward the nominal
route: the proposed recovery must satisfy the
remaining encounter and clearance conditions.
Previously released hazards are included again
whenever the new maneuver could bring the OS
close to them.

\subsection{Critical and collision margins}
\label{sec:clearance_margins}
The OS collision ellipse approximates its hull envelope; a containing critical ellipse defines preferred clearance. Moving targets and static obstacles use elliptical approximations of their hulls and physical extents, without additional hazard-side clearance. Let $p_{\mathrm{OS}}$ and $p_h$ be ellipse centers and $d_h=p_h-p_{\mathrm{OS}}$. A centered ellipse with semiaxes $a,b>0$ and inertial-frame orthonormal axes $q_1,q_2$ is
\[
 \mathcal{E}=\{a\xi_1q_1+b\xi_2q_2:\xi_1^2+\xi_2^2\leq1\}.
\]
Translation by its center locates it in the navigation plane. Its support function gives the maximum projected extent along unit direction $n$:
\[
 h(n)=\max_{x\in\mathcal{E}}n^\top x
 =\sqrt{a^2(n^\top q_1)^2+b^2(n^\top q_2)^2}.
\]
Thus, projection along a principal axis gives its semiaxis, and symmetry gives $h(-n)=h(n)$. Let $h_{\mathrm{OS,coll}}$, $h_{\mathrm{OS,crit}}$, and $h_h$ denote the two OS supports and the common hazard support. The directional collision gap is $g_{{\rm coll},h}(n)=n^\top d_h-h_{\mathrm{OS,coll}}(n)-h_h(-n)$. A positive gap separates the projected intervals; a negative gap along one direction does not exclude separation along another. The signed margins therefore maximize the directional gap:
\begin{align}
 m_{{\rm coll},h}
 &=\max_{\norm n=1}
 \left[
 n^\top d_h-h_{\mathrm{OS,coll}}(n)-h_h(-n)
 \right],
 \label{eq:margin}\\
 m_{{\rm crit},h}
 &=\max_{\norm n=1}
 \left[
 n^\top d_h-h_{\mathrm{OS,crit}}(n)-h_h(-n)
 \right].
 \label{eq:critical_margin}
\end{align}
For exact maximization, positive, zero, and negative values indicate separation, contact, and overlap of the adopted domains, respectively. Collision-domain overlap corresponds to physical contact only to the accuracy of the hull approximations. Because $h_{\mathrm{OS,crit}}(n)\geq h_{\mathrm{OS,coll}}(n)$ for every unit $n$, $m_{{\rm crit},h}\leq m_{{\rm coll},h}$. Hence $m_{{\rm crit},h}<0<m_{{\rm coll},h}$ represents loss of preferred clearance without collision-domain overlap. The critical margin is not generally a fixed offset
from the collision margin because the domain
dimensions, orientations, and maximizing separation
directions can differ. Each margin is therefore
computed separately using its corresponding domain
geometry.

A finite directional scan with local refinement gives a lower approximation to the exact maximum, subject to numerical accuracy. A positive evaluated gap supplies a separating direction; a nonpositive value may miss a small positive gap and requires refinement or an independent geometric check near contact. Candidate assessment uses reference OS poses and time-matched hazard predictions; execution assessment uses simulated or measured OS states. Discrete-time checks characterize sampled states only, requiring temporal refinement or an intervening-motion bound to assess between-sample clearance independently of directional accuracy.

Candidate screening follows a hierarchy of encounter
preferences and clearance requirements. The planner
first seeks an encounter-preferred maneuver that
preserves critical clearance, then considers
collision-clearance fallback under the same encounter
restrictions. Further tiers relax the nominal
COLREGs-oriented preferences, allowing potentially
non-compliant alternatives, while again seeking
critical clearance before collision-clearance
fallback. The accepted tier identifies both the
encounter policy and the required clearance level;
the physical margin definitions remain unchanged.

These searches, including applicable current-state
continuations, are bounded by the available planning
time budget. If no acceptable replacement is found,
feedback control continues with the active reference
and configured speed-fallback logic while further
planning attempts are scheduled. Loss of reference
viability triggers emergency escalation and is
explicitly recorded as uncertified execution.
Execution outcomes, including any collision-domain
overlap, are retained in the results.

An unsuccessful search therefore indicates that no
acceptable replacement was found among the candidates
examined within the available time. It does not
establish that collision was unavoidable: that
conclusion would require demonstrating that no
admissible control could prevent collision under
the assumed dynamics and constraints.

\subsection{Coupled geometry and preliminary timing search}
\label{sec:geometry_timing_search}
The planner searches geometry and design speed together. Admissible speed levels are tested low to high, retaining the highest accepted tested level within the tier and time budget. Each level may require different turn lengths, displacement, or passage geometry. Design speed is a construction parameter, not an instantaneous or constant executed speed.

Spatial samples store cumulative arc length $s_k$, position $p_k$, heading $\psi_k$, and curvature $\kappa_k$. Preliminary faster/slower progress estimates $t_k^{\rm fast},t_k^{\rm slow}$ incorporate the initial state, constraints, and design speed, allowing hazard timing to influence geometry before detailed assignment. They are screening bounds, not proof that every intermediate time is reachable or clear.

Section~\ref{sec:speed_assignment} constructs one explicit speed profile and clock. Failed timing can trigger revised ceilings or another geometry--speed trial; changed geometry requires reassessment. This search feedback is distinct from measured-state execution feedback, which updates tracking, monitoring, and later requests. The independent PWA response never replaces the executing OS state.

\subsection{Event-triggered planning and maneuver continuation}
Monitoring and feedback run concurrently with a separate asynchronous planning process. Events define current-state searches over admissible templates, geometry, and speed, subject to a job deadline and feasibility, timed-clearance, encounter-policy, and recovery checks.

If no complete avoidance/recovery plan is accepted, a finite continuation may settle yaw, hold course, or turn within the applicable policy. It starts from measured position, heading, speed, and yaw rate. Checks include previously passed hazards that could be approached again and a predicted continuation toward encounter resolution; acceptance does not certify the remaining route. Before activation, updated-state and hazard checks reassess entry and passage after planning latency.

Finite-command completion without a successor triggers another planning event. After physical release, the planner seeks a smooth route connection with tangent alignment and feasible speed recovery; otherwise another checked passing continuation may be required. Command completion, hazard release, route capture, and waypoint arrival are distinct events.

Specified maneuver preferences may be relaxed when the nominal policy yields no accepted candidate, retaining critical-clearance priority and collision-clearance fallback within the applicable hierarchy. Accepted tiers and relaxations are logged. Search failure records an unresolved encounter: feedback retains the active reference with configured speed fallback, and lost viability triggers emergency escalation and explicitly uncertified execution. Further bounded attempts use updated conditions without guaranteeing a safe successor. Execution forecasts account for measured progress, remaining reference speed, and active overrides (Section~\ref{sec:speed_assignment}).

\subsection{Proposed clearance-reserve variant: CREST+}
\label{sec:crest_reserve_extension}
CREST+ augments CREST with planning reserve, controlled-response admission, forecast-validity checks, and additional continuation search. Vessel/PWA models, the common feedback gain, and physical domains are retained. Both critical-clearance tiers precede collision-only fallback. Study~5 evaluates this extension.

\begin{figure}[!tbp]
\centering
\includegraphics[width=\linewidth]{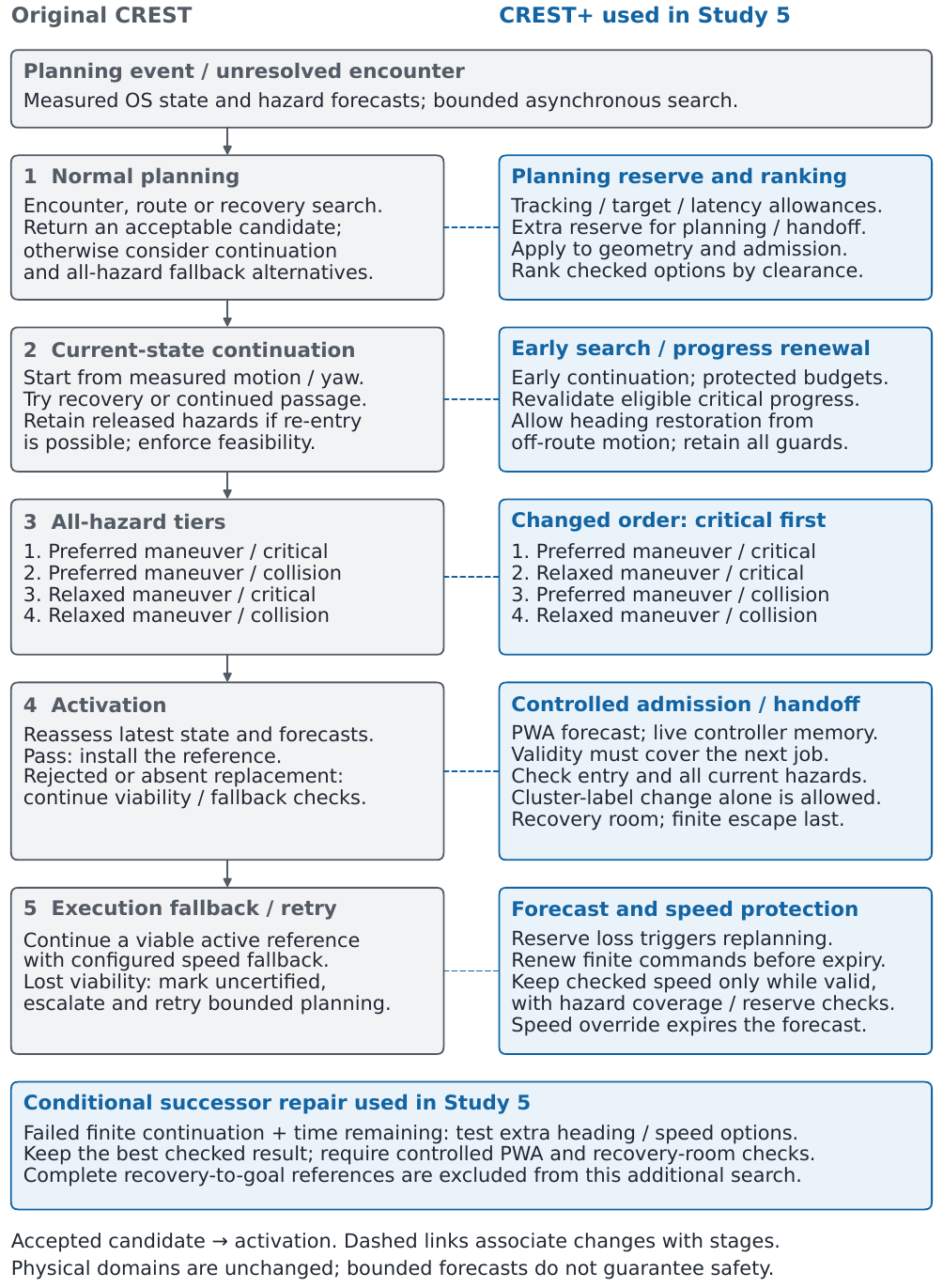}
\caption{Fallback structure evaluated in Study~5: Original CREST (gray) and CREST+ additions or changes (blue). Gray arrows group failure paths; any accepted candidate proceeds to activation. Dashed links associate changes with stages. The bottom panel is conditional search before final failure handling, restricted to finite continuations. Preferred/relaxed tiers concern maneuver preferences; physical domains remain unchanged.}
\label{fig:fallback_structure}
\end{figure}

Both CREST and CREST+ use model-based planning.
Original CREST constructs references using
model-derived maneuvering limits, reachable speed
profiles, and timed-clearance checks. CREST+ adds
closed-loop candidate assessment using the transient
affine PWA vessel model and the shared controller.
Candidate acceptance therefore also depends on
the predicted controlled response, rather than
reference feasibility alone. Fig.~\ref{fig:fallback_structure} shows original CREST and the accumulated CREST+ changes evaluated in Study~5, including planning/handoff reserve, controlled admission, forecast renewal, and speed-profile protection. Finite continuation already belongs to CREST. In the evaluated configuration, the additional successor-repair search is restricted to failed finite continuations and excludes complete recovery-to-goal references. Extending that eligibility is proposed after the Study~5 failure analysis; it is not part of the evaluated method.

\paragraph{Additional clearance allowances}
With $L_0=L_{pp}$ and $T_0=L_0/U_0$, the base allowances are
\begin{align}
 b_{\rm coll}^{*}
 &=a_e+I_{\rm mov}(a_p+a_vT_f^{*})+a_{\ell}\tau_{\ell}^{*},
 \label{eq:crest_reserve_collision_allowance}\\
 b_{\rm crit}^{*}&=b_{\rm coll}^{*}+a_{\rm pref},
 \label{eq:crest_reserve_critical_allowance}\\
 b_d&=L_0b_d^{*},\qquad d\in\{\mathrm{coll},\mathrm{crit}\}.
 \label{eq:crest_reserve_dimensional_allowances}
\end{align}
The dimensional quantities $\varepsilon_e=L_0a_e$, $\varepsilon_p=L_0a_p$, $\varepsilon_v=U_0a_v$, and $\varepsilon_{\ell}=U_0a_{\ell}$ represent assumed tracking error, target-position error, target velocity-vector error, and residual velocity discrepancy during planning. Thus $b_{\rm coll}=\varepsilon_e+I_{\rm mov}(\varepsilon_p+\varepsilon_vT_f)+\varepsilon_{\ell}\tau_{\ell}$. The indicator $I_{\rm mov}$ activates target terms for sets containing moving hazards; $c_{\rm pref}=L_0a_{\rm pref}$ adds preferred critical reserve. Planning uses the maximum job allowance for $\tau_{\ell}$, and activation uses the larger of this allowance and snapshot age. Propagated target motion is not counted again as uncertainty.

The fixed coefficients used in Study 5 are
\[
(a_e,a_p,a_v,T_f^*,a_{\ell},a_{\rm pref})=(0.05,0.01,0.02,0.75,0.01,0.05).
\]
For $L_0=320$~m, $U_0=7.7$~m/s, moving hazards, and $\tau_{\ell}=30$~s, they give $b_{\rm coll}^*=0.08222$, $b_{\rm crit}^*=0.13222$, or $b_{\rm coll}=26.31$~m and $b_{\rm crit}=42.31$~m outside the physical domains.

\paragraph{Reserve for planning and handoff continuity}
A newly installed forecast should leave time for another planning attempt. With job allowance $T_{\rm job}$, action reserve $T_{\rm act}$, control interval $\Delta t$, and assumed snapshot age $\tau_s$, define
\begin{align}
 T_{\rm next}&=T_{\rm job}+T_{\rm act}+2\Delta t,
 \qquad H=\tau_s+T_{\rm next},\quad H^*=H/T_0,\notag\\
 \Delta b_{\rm cont}^{*}
 &=I_{\rm mov}\left(a_vH^*+\tfrac12a_{\rm err}^{*}(H^*)^2\right),
 \qquad \bar b_d^{*}=b_d^{*}+\Delta b_{\rm cont}^{*}.
 \label{eq:crest_continuity_reserve}
\end{align}
Here $a_{\rm err}^{*}=0.15$ corresponds to assumed acceleration-error magnitude $\varepsilon_a=(U_0^2/L_0)a_{\rm err}^{*}=0.02779$~m/s$^2$. With $T_{\rm job}=\tau_s=30$~s, $T_{\rm act}=5$~s, and $\Delta t=2$~s, $T_{\rm next}=39$~s and $H=69$~s. The additional planning reserve is $76.79$~m, giving $\bar b_{\rm coll}^*=0.32217$ and $\bar b_{\rm crit}^*=0.37217$, or $103.10$ and $119.10$~m. Geometry and planning admission use $\bar b_d=L_0\bar b_d^*$; reserve monitoring uses the base $b_d$. These additive engineering allowances are not calibrated uncertainty bounds or a certified nonlinear tracking tube.

\paragraph{Geometry, acceptance, and activation}
For candidate $q$, let $\widehat m_{d,h}^{\min}(q)$ be the smallest predicted margin over the assessed samples. Planning admission requires
\begin{equation}
\begin{aligned}
 \widehat m_{{\rm coll},h}^{\min}(q)&\geq L_0\bar b_{\rm coll}^{*},
 &&h\in\mathcal H_{\rm coll}(q),\\
 \widehat m_{{\rm crit},h}^{\min}(q)&\geq L_0\bar b_{\rm crit}^{*},
 &&h\in\mathcal H_{\rm crit}(q).
\end{aligned}
\label{eq:crest_reserve_admission}
\end{equation}
Collision-only tiers omit the second condition; larger existing guards remain active. Projected displacement/release geometry, coarse screening, and detailed assessment use the same planning allowances. After reference-feasibility checks, each shortlisted
candidate is evaluated through a closed-loop forecast
using the transient affine PWA vessel model in
Eq.~\eqref{eq:pwa}, together with the common
$H_\infty$/ILOS controller and actuator dynamics.
Admission requires the predicted controlled
trajectory to satisfy the applicable clearance
and feasibility conditions. Forecasts retain the runtime controller memory with the integral resets used on reference changes; they do not perform nonlinear MMG rollouts for every candidate.

Forecast validity uses the controlled-response margin remaining above the base allowance evaluated with zero latency. Let this slack be $s_q$, taking both domains in critical tiers and collision only in fallback tiers. For moving hazards,
\begin{equation}
 h_q=\min\!\left\{2T_0,\ \sup\{h\geq0:\varepsilon_vh+\tfrac12\varepsilon_ah^2\leq s_q\}\right\},
 \qquad t_{\rm valid}=\min\{t_{\rm pred,end},t_s+h_q\}.
 \label{eq:crest_forecast_validity}
\end{equation}
Nonpositive slack gives $h_q=0$. Activation requires more than $T_{\rm next}$ remaining validity; a complete forecast ending inside the goal disk may use its shorter remaining duration. Updated-state entry tolerances and all-current-hazard collision/base-reserve checks still apply, together with critical checks for the declared critical set. A changed cluster label alone does not discard an otherwise compatible result: hazard coverage and encounter obligations must remain valid. These finite-horizon screens do not guarantee future executed clearance.

\paragraph{Selection among checked alternatives}
Let $M_d(q)$ be the minimum predicted margin across assessed hazards and samples. Within an acceptance tier,
\begin{equation}
 \Phi(q)=\begin{cases}
 M_{\rm coll}(q),&\text{collision tier},\\
 M_{\rm crit}(q),&\text{free critical continuation},\\
 \min\{M_{\rm crit}(q),\gamma L_0\bar b_{\rm crit}^{*}\},&\text{other critical tiers},
 \end{cases}
 \label{eq:crest_reserve_ranking}
\end{equation}
where $\gamma=1.5$ and ``free'' relaxes specified maneuver preferences. Ordinary selection compares encounter-preference rank, decreasing $\Phi$, geometric cost, then duration. Thus $\bar b_{\rm crit}$ determines admission and the capped ranking target, whereas $\bar b_{\rm coll}$ determines collision-tier admission. The outer design-speed search still favors the highest accepted tested speed. Only examined alternatives are ranked; no global clearance or minimum-time optimum is claimed.

\paragraph{Reserve-loss events and speed consistency}
An unreleased hazard enters the reserve-threat set when
\begin{equation}
 \widehat m_{{\rm crit},h}^{\min}<L_0b_{\rm crit}^{*}
 \quad\text{or}\quad
 \widehat m_{{\rm coll},h}^{\min}<L_0b_{\rm coll}^{*}.
 \label{eq:crest_reserve_loss}
\end{equation}
Entry triggers planning; clearing a persistent threat requires
\begin{equation}
 \widehat m_{{\rm crit},h}^{\min}\geq L_0(b_{\rm crit}^{*}+0.02),
 \qquad \widehat m_{{\rm coll},h}^{\min}\geq L_0b_{\rm coll}^{*}.
 \label{eq:crest_reserve_hysteresis}
\end{equation}
Hysteresis prevents repeated threshold-crossing events, while unresolved-search retries remain possible. A collision-tier fallback can therefore trigger a search for improved critical reserve. Finite continuations request a successor before command completion or forecast expiry, reserving a planning interval and physical-response time. With the evaluated settings, validity-based renewal begins when at most 35~s remain. Monitoring is refreshed after installation. The checked speed profile is retained only while its forecast is valid, all current hazards are covered, and the current collision-reserve screen passes. A material speed override expires the previous forecast and requests an updated continuation; physical margins are still evaluated from the actual MMG trajectory.

\paragraph{Continuation search and protected budgets}
Reserve loss or absence of a collision-safe sampled speed can trigger current-state continuation before reconstruction against obsolete release planes. Checks retain measured pose, speed, yaw, reachable braking, actuator limits, and all observed hazards, including released hazards vulnerable to re-entry. Up to four speed levels are tested, low to high. The early stage receives
\begin{equation}
 T_{\rm quick}=\min\{T_{\rm quick}^{\max},\eta_{\rm quick}T_{\rm job}\},
 \label{eq:crest_reserve_quick_budget}
\end{equation}
with $T_{\rm quick}^{\max}=4$~s and $\eta_{\rm quick}=0.25$. CREST+ tests preferred critical, relaxed critical, preferred collision, then relaxed collision tiers. Original CREST tests collision-clearance fallback
under the nominal encounter preferences before
considering maneuvers with relaxed preferences
that preserve critical clearance. In CREST+, individual search stages receive limited
shares of the planning time budget, reserving time for
later fallback attempts without extending the
overall deadline. An eligible active reference can
be retained after revalidation from the current
state confirms the required critical clearance,
preserving its timing and execution progress.

Recovery-room checks determine whether a
geometrically admissible connection to the nominal
route can be constructed from the predicted state
at command completion. That connection still
requires timed-clearance assessment before execution.
If no recoverable candidate is accepted, a finite
escape maneuver may be selected as a last resort,
provided that it passes the applicable controlled-response
and clearance checks. Subsequent route recovery
then remains an unresolved planning task.

If the established search admits no successor for an active finite continuation, an additional search uses the remaining job time budget. Current-state constant-velocity estimates order route-restoration and additional heading/speed requests, including admissible $\pm20^\circ$, $\pm40^\circ$, and $\pm60^\circ$ changes. Two smooth heading-response scales and reachable braking provide advisory ordering only; controlled PWA, clearance, and recovery-room checks remain mandatory. Among checked successors, encounter rank precedes $\Phi$, with route-heading error breaking ties. The best checked candidate is retained during further trials, including when a later child stage expires. Failure invokes the existing viability, speed-fallback, escalation, and retry logic; it establishes neither global infeasibility nor unavoidable collision.

\paragraph{Remark on online adaptation}
The evaluation uses fixed coefficients and current-state forecasts. Future work could update uncertainty allowances from timestamp-, horizon-, and reference-matched observations, retaining prescribed preferred reserve and conservative floors. Such empirical adaptation requires separate evaluation and would not itself guarantee clearance.

\section{Speed assignment and trackable reference generation}
\label{sec:speed_assignment}

\subsection{Design speed, local speed profile, and path progress}
Reachability-based speed assignment is adapted from the TOPP-RA formulation of \citet{pham2018}. It converts a candidate geometry and its preliminary timing information into an explicit reference speed profile and timestamp sequence. Three quantities must be distinguished: the candidate design speed used in the geometry search, the resulting local reference speed along the path, and the actual OS speed produced by the closed-loop OS dynamics. Braking, turning constraints, phase requirements, and hazard timing can make the local reference speed lower than the selected design-speed level; the actual speed approaches the reference through the actuator and vessel response.

Using dimensional quantities, let $s$ denote arc length along the selected path, $U=ds/dt\geq0$ its reference speed, and $a_U=dU/dt$ the tangential acceleration. With $x=U^2$, the chain rule gives $dx/ds=(2U\dot U)/U=2a_U$ for $U>0$. Assuming constant tangential acceleration over each spatial interval gives
\begin{equation}
 \frac{dx}{ds}=2a_U,
 \qquad
 x_{k+1}=x_k+2\Delta s_k a_{U,k},
 \label{eq:topp}
\end{equation}
where $x_k=U_k^2$ and $\Delta s_k=s_{k+1}-s_k$. Thus, a change in speed must be achievable over the available path distance. Selecting a low design speed does not reset the OS speed or remove the distance required for braking. The initial condition is supplied by the planning snapshot, or by the predicted activation state when deferred activation is considered; installation is checked again against updated conditions.

\subsection{Maneuvering constraints and local speed ceilings}
The speed profile must satisfy
\begin{equation}
 \begin{aligned}
 U_{\min}&\leq U\leq U_{\max},\\
 -a_{\mathrm{dec}}(U)&\leq a_U
                       \leq a_{\mathrm{acc}}(U),\\
 |U\kappa|&\leq r_{\max},
 \end{aligned}
 \label{eq:speed_turning_constraints}
\end{equation}
where $a_{\mathrm{acc}}(U)$ and $a_{\mathrm{dec}}(U)$
are positive acceleration and deceleration limits
obtained from the offline maneuvering envelope,
and $r_{\max}$ is the adopted angular-rate limit.

Curvature variation introduces an additional turning
demand. The path-tangent angular rate and acceleration
are
\begin{equation}
 r_{\mathrm{ref}}=U\kappa,
 \qquad
 \dot r_{\mathrm{ref}}
 =a_U\kappa+U^2\kappa_s,
 \qquad
 \kappa_s=\frac{d\kappa}{ds}.
 \label{eq:reference_yaw_demand}
\end{equation}
The path-tangent rate approximates hull yaw rate when
the difference between heading and path-tangent direction
varies slowly. Assuming a local first-order Nomoto approximation,
$T_N\dot r+r=K_N\delta$, yields the rudder-authority
screen
\begin{equation}
 \left|
 U\kappa+T_N\left(a_U\kappa+U^2\kappa_s\right)
 \right|
 \leq |K_N|\delta_{\mathrm{lim}},
 \label{eq:yaw_authority_constraint}
\end{equation}
where $T_N>0$ and $K_N\neq0$ are selected for the
relevant speed and turning direction, and
$\delta_{\mathrm{lim}}$ is the available rudder
amplitude for screening. The coefficient $K_N$
is distinct from the feedback matrix $K$.

This constraint couples path geometry, speed, and
acceleration. At an entry point with $\kappa=0$,
it reduces to
$T_NU^2|\kappa_s|\leq|K_N|\delta_{\mathrm{lim}}$.
Thus, modest maximum curvature can still produce
excessive turning demand if curvature is introduced
too rapidly. Reducing speed or lengthening the
geometric transition can reduce this demand;
changing the geometry requires renewed parameterization.

For each spatial interval, assuming constant tangential
acceleration,
\[
 a_{U,k}=\frac{x_{k+1}-x_k}{2\Delta s_k},
 \qquad
 \Delta t_k=\frac{2\Delta s_k}{U_k+U_{k+1}}.
\]
A complementary discrete inverse-Nomoto check is
\begin{equation}
 \begin{aligned}
 \delta_{\mathrm{req},k}
 &=
 \frac{r_{\mathrm{ref},k+1}
       -\alpha_k r_{\mathrm{ref},k}}
      {K_N(1-\alpha_k)},\\
 \alpha_k&=\exp(-\Delta t_k/T_N),
 \qquad
 |\delta_{\mathrm{req},k}|\leq\delta_{\mathrm{lim}}.
 \end{aligned}
 \label{eq:discrete_rudder_screen}
\end{equation}
This check assumes constant local Nomoto coefficients
and rudder input over the interval. It assesses
amplitude demand; actuator-rate limits and response
delays require closed-loop assessment.

The local speed ceiling combines the applicable design-speed restriction, turning and sustainable-maneuvering limits, and phase-dependent speed requirements. A lower maneuvering-speed ceiling is approached through a reachable deceleration transition rather than imposed as an instantaneous speed change. Phase requirements enter the same calculation: in the reported configuration, recovery requests $2U_0/3$ and route following requests $U_0$. These are requested levels, subject to tighter physical or hazard-related limits, rather than speeds guaranteed throughout those phases. The continuous and discrete Nomoto expressions describe reduced authority screens; their enforcement depends on the enabled constraint configuration and does not constitute a nonlinear closed-loop tracking certificate.

\subsection{Backward and forward speed propagation}
The backward sweep propagates an approximate controllable speed envelope from the final station, reducing upstream speeds through bounded transition searches under acceleration, braking, and enabled turning constraints. Thus a low-speed turn can require braking on the preceding straight. It is not an unrestricted reachable-set calculation.

The forward sweep starts at the supplied OS speed and selects compatible successors, using bounded probing/refinement for the faster profile. Every resulting interval is checked; an infeasible transition rejects the profile rather than assuming an artificially low initial speed. The outer design-speed search repeats geometry/timing trials and retains the highest accepted tested level within its tier and budget.

Once the nodal speeds have been selected, the interval travel times define the reference clock:
\begin{equation}
 t_0^{\rm rel}=0,\qquad
 t_{k+1}^{\rm rel}=t_k^{\rm rel}+\Delta t_k,
 \qquad
 t_k^{\rm abs}=t_{\rm start}+t_k^{\rm rel}.
 \label{eq:reference_clock}
\end{equation}
Here $\Delta t_k=2\Delta s_k/(U_k+U_{k+1})$, protected by a numerical speed floor, and $t_{\rm start}$ is proposed activation time. The reference stores position, heading, curvature, speed, and timestamps; its clock replaces preliminary arrival windows for detailed assessment.

\subsection{Timed hazard assessment and planning feedback}
\label{sec:timing_feedback}
Candidate OS and hazard poses are assessed at matching absolute times. A clear spatial path can fail when both vessels reach a crossing together; reachable slowing may permit later passage. Arrival constraints or predicted collision can trigger bounded upstream speed-ceiling reductions and renewed backward--forward timing, preserving braking reachability and the speed floor. Every revised profile is reassessed against all applicable hazards and policies.

Unsuccessful repair rejects the candidate; other geometries/speeds may be tested while time budget remains. Highest accepted tested design speed does not imply global minimum duration, and untested levels have no feasibility verdict. Original CREST does not require a controlled PWA rollout for every online candidate; CREST+ adds controlled-response admission as specified in Section~\ref{sec:crest_reserve_extension}. Neither reference feasibility nor a finite reduced-model forecast certifies nonlinear execution.

\subsection{Updating the execution forecast}
\label{sec:execution_speed_forecast}
The OS and targets may progress differently from planning predictions. Monitoring projects measured OS position onto the active path and forecasts the remaining reference profile from the current speed, including upcoming braking/acceleration within the adopted limits. Active supervisory speed restrictions are included through reachable transitions and recorded separately from the accepted profile.

Updated OS/hazard forecasts share timestamps. This avoids extrapolating current speed throughout the maneuver or assuming instantaneous slowing. Forecast updates do not replace geometry; material intervention conditions request replanning under Section~\ref{sec:hazard_sets} while feedback tracks the incumbent.

\section{Common-gain robust control, ILOS guidance, preview, and route recovery}
\label{sec:control}

Offline design prepares one common feedback matrix $K$ and preview settings. Online regional coefficients and operating-point data supply feedforward, while measured/estimated OS feedback tracks the accepted reference.

\subsection{Control structure and feedback coordinates}

Before limits and auxiliary compensation, the schematic control law is
\[
a_c^*=a_{\mathrm{ff},i}^*-Kx_{e,i},
\]
where $a_c^*$ contains requested rudder and normalized shaft rate. Region $i$ changes feedforward and reference-dependent coordinates, while $K$ remains fixed.

The controller uses nine dimensionless feedback
coordinates:
\begin{equation}
 x_e=[e^*,\theta,\Delta U^*,\Delta v^*,\Delta r^*,
       \Delta\delta,\Delta n^*,I_e^*,I_U^*]^\top .
 \label{eq:state}
\end{equation}
Here $e^*=e/L_0$ is signed active-path cross-track error; $\theta$ is the wrapped difference between OS course $\psi+\beta$ and ILOS demand, with $\beta=\operatorname{atan2}(v,u)$; and $\Delta U^*=(U-U_{\rm ref})/U_0$ is total-speed error. The local reference deviations are $\Delta v^*=(v-v_{ref})/U_0$ and $\Delta r^*=(r-r_{ref})T_0$. Actual actuator deviations are $\Delta\delta=\delta-\delta_{\rm ff}$ (radians) and $\Delta n^*=(n-n_{\rm ff})/n_{\max}$. Finally, $I_e^*$ is the ILOS integral compensating persistent lateral error and $I_U^*$ integrates dimensionless speed error.

Regional model/reference data determine $v_{ref},r_{ref},\delta_{\rm ff},n_{\rm ff}$. Integrals evolve in $t^*$ with anti-windup. The structured rudder row uses course, sway, yaw, and rudder coordinates; propulsion uses speed, shaft state, and speed integral. Cross-track correction enters through ILOS. Reference speed/curvature select regional data, changing the physical-coordinate control law without switching independently tuned gains.

\subsection{Offline synthesis of the common feedback matrix}

Offline synthesis optimizes a single structured
feedback matrix $K$ across the $N_{\rm seed}$
equilibrium design models (121 in the numerical
studies). The $N_{\rm plant}$ transient regions
are used separately for closed-loop vessel-response
prediction. The common feedback matrix is synthesized using
a fixed-structure $H_\infty$ formulation, following
the nonsmooth optimization approach of
\citet{apkarian2006}. The design seeks to reduce
the largest disturbance-to-performance gain
among the local design models:
\begin{equation}
 \min_{K\in\mathcal K}\max_i\norm{T_{wz,i}(K)}_\infty,
 \qquad
 z=[Q_i^{1/2}x_e;R^{1/2}u_c].
 \label{eq:hinf}
\end{equation}
Here, $\mathcal K$ specifies the permitted feedback
structure, and $T_{wz,i}(K)$ is the closed-loop
transfer matrix from the disturbance inputs $w$
to the weighted performance outputs $z$ for model
$i$. The vector $u_c$ contains the control-effort
variables used in synthesis, while $Q_i$ and $R$
weight state deviations and control effort,
respectively. The same matrix $K$ is used for
all models included in the synthesis and retained in both execution loops. No new $H_\infty$ certificate over the four-coordinate transient bank is implied. The disturbance vector is
$w=[w_\theta,w_u,w_v,w_r]^\top$.
Its components enter the dimensionless heading-error,
surge-velocity, sway-velocity, and yaw-rate equations
of the local augmented model, respectively.
In the present implementation, the heading-error
channel is scaled by 0.1, while the remaining
channels have unit scaling. These inputs specify
the disturbance pathways considered in robust
synthesis, and the resulting $H_\infty$ performance
is interpreted with respect to these channels
and their chosen scaling.

These channels are not a calibrated environmental model. Future vessel-response and environmental data should refine their magnitudes and scaling before renewed synthesis and validation. Pole constraints, gain bounds, and sparsity accompany Eq.~\eqref{eq:hinf}; nonsmooth tuning does not ensure global optimality, and its norm is not a tracking error in meters.

Design models express heading deviation relative to each operating point's sideslip-corrected tangent; execution instead uses total-speed error and ILOS coordinates. These transformations and regional dynamics remain relevant despite fixed $K$.

\subsection{Integral line-of-sight guidance}

Integral line-of-sight (ILOS) guidance compensates persistent lateral error \citep{borhaug2008}. The present dimensionless form adds sideslip compensation, command limits, anti-windup, and recovery restrictions.

Let $z_I\equiv I_e^*$ denote its dimensionless
integral state, $\Delta^*>0$ the dimensionless
lookahead distance, $k_I$ the integral gain,
and $\gamma$ the local path-tangent heading.
The nominal guidance law is
\begin{align}
 \chi_c&=\gamma-\arctan
 \frac{e^*+k_Iz_I}{\Delta^*},\\
 \frac{dz_I}{dt^*}&=
 \frac{e^*(\Delta^*)^2}
 {(\Delta^*)^2+(e^*+k_Iz_I)^2}.
 \label{eq:ilos}
\end{align}
The requested course $\chi_c$ gives heading demand $\psi_c=\chi_c-\beta$. Correction limits and anti-windup restrict demand and integral growth; recovery may further constrain guidance.

For Eq.~\eqref{eq:ilos}, linearization about zero
tracking error, assuming ideal course tracking
on a fixed straight line and constant $U^*$,
$\Delta^*$, and $k_I$, gives
\begin{equation}
 e^{*\prime\prime}
 +\frac{U^*}{\Delta^*}e^{*\prime}
 +\frac{U^*k_I}{\Delta^*}e^*=0,
 \qquad
 k_I=\frac{U^*}{4\xi^2\Delta^*}.
 \label{eq:damping}
\end{equation}
Primes denote dimensionless-time derivatives. $\xi=1$ targets critical damping of this ideal guidance approximation, relating speed, lookahead, and integral gain. Actual response also depends on sway, yaw, actuators, and constraints. Separately, synthesis requires damping ratio at least 0.9 in sampled straight-motion closed-loop models with $U^*\geq0.35$. This does not constrain intermediate operating points or regional transitions; nonlinear overshoot and route crossings require closed-loop assessment.

\subsection{Finite reference preview}

Curvature preview anticipates upcoming turns to
compensate for the vessel's steering and yaw-response
lag. In the presented implementation, the feedforward
calculation uses a configured horizon
$T_P^*=T_P/T_0=2$, corresponding to $83.12$~s (the
nominal travel time over two ship lengths).
Reference curvature is evaluated at five equally
spaced times over this window and combined using
weights $[1,2,2,2,1]/8$. This provides anticipation
with a fixed number of reference evaluations per
control update.  It is neither a transport delay nor a Smith predictor. A separate speed-preview horizon and acceleration feedforward support propulsion, while the current reference speed obtained through reachability-based speed assignment remains the speed-tracking target. Joint offline tuning with feedback assesses lag versus premature deviation through tracking, actuator, and clearance measures; preview does not increase actuator authority.

\subsection{Route recovery and straight-segment entry}

Recovery uses the measured or estimated OS state
and the active path segment. Recovery tolerances
are assessed offline through closed-loop simulations
of the transient affine PWA vessel model in
Eq.~\eqref{eq:pwa}, using the common
$H_\infty$/ILOS controller and actuator limits. At straight-segment entry, the ILOS integral is reset to remove residual turn-induced guidance, while physical position, velocities, yaw, and actuators remain continuous.

For entry error $e_0$ outside tolerance $\varepsilon_e>0$, define $\sigma_e=\operatorname{sign}(e_0)$. Recovery seeks decreasing $|e|$ while maintaining $\sigma_e e(t)\geq-\varepsilon_e$; entry within tolerance instead seeks continued containment. On a fixed straight segment, $\dot e=n_{\rm ref}^{\top}\dot p_{\rm OS}$. The nominal ILOS normal-velocity request is projected onto the interval allowed by this envelope and course-correction limits, then converted to course demand. An empty interval flags incompatible local guidance restrictions, not globally impossible recovery.

The projection cannot instantaneously remove sway or yaw; actuator response and speed also determine realized motion. Offline tests therefore assess crossings beyond tolerance, peak overshoot, tracking error, actuator demand, and time to regain tangency. These complement sampled-model damping tests and guide parameter selection without guaranteeing overshoot-free nonlinear motion.

\section{Numerical methodology and results}
\label{sec:numerical}
Studies~1--4 cover canonical encounters, paired multi-hazard scenes, planning ablations, and comparative robustness. Study~5 compares CREST+ with the CREST robustness records. Runs use an Intel Core i7-1165G7 processor
(2.80~GHz, four cores and eight logical processors)
with 16~GB RAM, running 64-bit Windows and MATLAB
R2026a, with MEX kernels and separate-process
CREST/+ planning.
The code used in the studies presented below,
including the graphical user interface, is available
as supplementary material in a public repository.

\subsection{MVO and MMG-MPC implementation and parameterization}
\label{sec:baseline_implementation}
MVO adapts velocity-obstacle selection \citep{fiorini1998,zhao2022} with capability screening and encounter masks. MMG-MPC adapts finite-behavior nonlinear prediction \citep{JohansenPerezCristofaro2016}; related experimental work addresses restricted environments \citep{HeRosalesZwijnsvoorde2025MPC}. Both use the command bank in Table~\ref{tab:baseline_parameters}, current-state constant-velocity traffic forecasts, and common baseline MMG/actuator dynamics and servos. CREST retains its trajectory controller.

For a constant candidate velocity $v_c$, the finite-horizon velocity-obstacle set is
\begin{equation}
\operatorname{VO}_h(T)=\{v_c:\exists\tau\in[0,T],\ \norm{p_h(t_k)+\tau v_h-p_{\rm OS}(t_k)-\tau v_c}\le R_{\rm OS}+R_h\}.
\label{eq:vo_set}
\end{equation}
Each radius circumscribes the corresponding ellipse; the two OS radii distinguish collision and critical clearance. Implementation accounts for the transition from measured velocity through an offline-capability-based kinematic prediction:
\begin{align}
\hat U_{j+1}&=\hat U_j+\operatorname{clip}(U_c-\hat U_j,-a_d\Delta t,a_a\Delta t),\notag\\
\hat\chi_{j+1}&=\hat\chi_j+\operatorname{clip}(\operatorname{wrap}(\psi_c-\hat\chi_j),-r_{\max}\Delta t,r_{\max}\Delta t),\notag\\
\hat p_{j+1}&=\hat p_j+\tfrac12\Delta t(\hat v_j+\hat v_{j+1}).
\label{eq:vo_transition}
\end{align}
Here $a_a,a_d$ and the speed-dependent yaw bound $r_{\max}$ come from offline maneuverability data. Closest relative separation is evaluated on each predicted segment, with closest time restricted to that segment. This screen represents finite acceleration and turning authority, but does not propagate nonlinear yaw inertia, sway, and actuator states. MVO performs no online nonlinear MMG candidate rollout in this implementation.

With preferred LOS velocity $v_p$, previous command $(U_-,\psi_-)$, and minimum predicted collision gap $\underline m_c$, its objective within an acceptance tier is
\begin{equation}
J_{\rm VO}=\frac{\norm{v_c-v_p}^2}{U_0^2}
+0.05\left(\frac{U_c-U_-}{U_0}\right)^2
+0.15\operatorname{wrap}(\psi_c-\psi_-)^2
+10^5\left[\frac{b_c-\underline m_c}{L_{pp}}\right]_+^2,
\label{eq:baseline_objective}
\end{equation}
where $[z]_+=\max(0,z)$ and $b_c=0.02L_{pp}$. Previous-command terms are omitted when unavailable. Circular geometry is conservative for fixed positions, but the approximate motion prediction does not certify nonlinear execution clearance.

MMG-MPC evaluates each candidate speed $U_c$ and LOS heading offset $\beta_c$ over the complete prediction horizon. The offset is retained while LOS guidance is recomputed from the predicted position. Command-rate limits and nonlinear vessel, actuator, and servo states are propagated from their measured/current values:
\begin{equation}
\hat x_{j+1}=F_{\rm MMG}(\hat x_j,\hat u_{c,j};\Delta t),\qquad
\hat x_0=x(t_k),\quad \psi^{\rm des}_{c,j}=\psi_{\rm LOS}(\hat p_j)+\beta_c.
\label{eq:baseline_prediction}
\end{equation}
Nominal MMG-MPC prediction shares the simulator's hydrodynamic coefficients and vessel/actuator/servo dynamics, a favorable matching condition. CREST uses reduced models and capability data with PWA-based feedback. Both retain imperfect constant-velocity traffic prediction. Study~4 perturbs execution coefficients only, leaving prediction/design nominal; it probes limited specified mismatch, not calibrated operational uncertainty. Real-vessel transfer therefore requires further validation.

The selected behavior supplies the first command; selection repeats at the next control update. This finite behavior search has no branching tree or beam pruning. Its objective is
\begin{align}
J_{\rm MPC}={}&H+0.35(1-U_c/U_0)^2+0.4\beta_c^2
+0.05\left(\frac{U_c-U_-}{U_0}\right)^2\notag\\
&+0.15\operatorname{wrap}(\psi_c-\psi_-)^2
+10^5\left[\frac{b_c-\underline m_c}{L_{pp}}\right]_+^2.
\label{eq:branch_cost}
\end{align}
Angles are in radians. The hazard term $H$ is the maximum, over prediction times $\tau_j$ and hazards, of a proximity penalty weighted by squared relative speed:
\begin{equation}
H=\max_{h,j}\frac{\norm{\hat v_j-v_h}^2}{U_0^2}
\frac{\left[(R_{\rm crit}-R_{\rm coll}+b_q)/\max(c_{h,j},0.01L_{pp})\right]^4}
{\max(1,\tau_j/T_0)}\,
\mathbf1_{q_{h,j}\le b_q}.
\label{eq:baseline_hazard_cost}
\end{equation}
Here $c_{h,j}$ and $q_{h,j}$ are predicted circular collision and critical gaps, $R_{\rm coll},R_{\rm crit}$ are the OS radii, and $b_q=0.04L_{pp}$. Thus nearby predicted conflicts receive greater weight, while the explicit clearance tiers remain separate from cost minimization.

\begin{table}[!tbp]\centering\small
\caption{Settings shared by the two baselines. Full controller and capability-table parameters are retained in the recorded configurations.}\label{tab:baseline_parameters}
\footnotesize
\begin{tabularx}{\linewidth}{@{}lX@{}}\toprule
Parameter & Setting\\\midrule
Control interval / prediction horizon & 2~s / 300~s\\
Prediction increment & 2~s\\
Desired speed levels $U_c/U_0$ & 0.35, 0.55, 0.75, 1.00\\
LOS heading offsets & $-90^\circ:15^\circ:90^\circ$\\
Candidate bank & 52 pairs plus previous command, before duplicate removal\\
Command increments per update & $0.65$~m/s and $7^\circ$\\
Additional baseline planning reserves (collision/critical) & $0.02L_{pp}$ / $0.04L_{pp}$ (6.4 / 12.8~m)\\\bottomrule
\end{tabularx}\end{table}

Both baselines test policy-consistent critical then collision clearance, followed by corresponding relaxed tiers; unresolved least-cost choices are flagged. Initial route-relative headings require at least $5^\circ$ ST for head-on/starboard crossing; port-side nonresponse permits ST or speed-only, and static/overtaking cases permit either side. These engineering masks do not implement all COLREG obligations. Relaxations and executed behavior are recorded separately. Shared baseline guidance supports route recovery; comparisons concern complete configured systems, not isolated planners under identical feedback.

The baseline servos request
\begin{equation}
\delta_c=K_\psi\operatorname{wrap}(\psi_c-\psi)+K_vv-K_rr,\qquad
n_c=\operatorname{sat}_{[0,n_{\max}]}\{\alpha_nU_c+K_{pU}(U_c-U)+K_{iU}I_U\}.
\label{eq:baseline_servo}
\end{equation}
Parameters are $(K_\psi,K_v,K_r)=(7.5,0.55,230)$ and $(\alpha_n,K_{pU},K_{iU})=(0.22294,2,0.003)$ in dimensional implementation units. Saturation-aware integration limits $|I_U|\leq800$~m; actuator constraints are $|\delta|\leq35^\circ$, $|\dot\delta|\leq1.76^\circ$/s, $0\leq n\leq2$~s$^{-1}$, and $|\dot n|\leq0.05$~s$^{-2}$. Shared baseline route/goal guidance supports recovery, while CREST uses its trajectory controller. 
\subsection{MEX acceleration and parallel CREST planning}
\label{sec:mex}
C++ MEX kernels \citep{MathWorksMEX2026} accelerate CREST/+ interpolation, ellipse separation, affine-model evaluation, PWA--actuator stepping, shared MMG execution, and MMG-MPC's batched nonlinear prediction. MVO uses vectorized MATLAB kinematic screening, not nonlinear candidate rollouts. Coordination remains in MATLAB. MEX reduces overhead without establishing deterministic timing.

CREST/+ search runs in a separate process while foreground monitoring/control track the incumbent. Updated-state/hazard checks precede activation. Foreground elapsed time and complete job latency are reported separately because they overlap.

\subsection{Common numerical methodology and assessment}
The OS has $L_{pp}=320$~m, beam 58~m, and $U_0=7.7$~m/s. Monitoring/control update every 2~s; coupled MMG/actuator dynamics use classical RK4 with nominal 0.2~s steps. Goal radius is 160~m. OS collision/critical ellipse semiaxes are $(194.60,34.45)$~m and $(327.37,114.38)$~m; hazards retain prescribed physical envelopes. Saved scenes fix initial states, routes, geometry, and target motion across algorithms. Forecasts use current observations without future replay. Execution uses MMG states as measurements; the independent PWA loop has separate states with the same CREST/+ gain/actuator model.

Assessment separates arrival, collision, critical-clearance loss, policy verdicts, duration, and computation. Common elliptical support-function metrics apply even when baseline planning uses circles. Nonpositive critical margin records lost reserve, not necessarily collision. Time-limit failures remain counted; arrival-time contrasts use only common collision-free successes, with stated denominators.

The behavioral audit uses executed motion, command intent, and physical hazard identity. Turn detection requires $10^\circ$ entry/$5^\circ$ exit hysteresis and 12~s persistence; speed detection uses $0.05U_0$ with half-threshold exit. Avoidance intervals within 20~s merge, with at most one violation per episode and hazard-level reasons retained. Initial turn, passage ahead/astern, port-side assistance, and overtaking are assessed when evidence permits; static obstacles receive no rule verdict. Binary reporting labels only detected violations non-compliant, grouping incomplete-evidence episodes with no-detected-violation outcomes. Unassessed counts/original labels are retained; this is not comprehensive COLREG compliance.

CPU95/99 are median per-run foreground wall-time quantiles; CPU$_{\max}$ is the largest cycle, including propagation, without pooling cycles. Job latency spans submission--return, including waiting/scheduling. Misses exceed recorded deadlines or explicit timeouts; deadlines may be shorter than 30~s. Canceled jobs without returned latency are excluded from quantiles and counted separately. Activation margins describe installation, not future clearance.

For projected normal error $e_\perp$ relative to the accepted spatial reference, and time-aligned speeds $U_a,U_b$, the root mean square error (RMSE) and maximum-error measures are
\begin{equation}
 E_{\perp,\mathrm{RMSE}}=\sqrt{\frac{1}{N}\sum_{k=1}^Ne_{\perp,k}^2},\quad
 E_{\perp,\max}=\max_k|e_{\perp,k}|,\quad
 E_{U,ab}=\sqrt{\frac{1}{N_{ab}}\sum_{k\in\mathcal V_{ab}}(U_{a,k}-U_{b,k})^2}.
 \label{eq:evaluation_tracking}
\end{equation}
The valid sample set is $\mathcal V_{ab}$, of size $N_{ab}$; the three speed comparisons use the common valid samples of reference, PWA, and MMG histories. Spatial tracking and time-aligned speed differences describe different errors. In the speed comparisons, $U_b$ serves as the comparison signal.

For every algorithm, nominal-route error $e_{{\rm route},k}$ projects executed position onto the original route. Its time-weighted RMSE is

\begin{equation}
 E_{{\rm route},{\rm RMSE}}=
 \left[\frac{1}{t_N-t_1}
 \sum_{k=1}^{N-1}\frac{e_{{\rm route},k}^2+e_{{\rm route},k+1}^2}{2}
 (t_{k+1}-t_k)\right]^{1/2}.
 \label{eq:evaluation_nominal_route_rms}
\end{equation}
Nominal-route RMSE includes deliberate detours; Eq.~\ref{eq:evaluation_tracking} instead measures departure from the accepted avoidance reference. Tables average per-run RMSE equally over all 30 scenes through their own termination, including failures. These are neither pooled-sample RMSE nor common-duration comparisons. Percentage contrasts recompute both means within paired resamples; unavailable reference-tracking values remain dashes, not substituted route RMSE.

Maneuvering activity is reported through cumulative executed heading and speed variation,
\begin{equation}
 J_\psi=\sum_k|\operatorname{wrap}_{[-\pi,\pi)}(\psi_{k+1}-\psi_k)|,
 \qquad J_U=\sum_k|U_{k+1}-U_k|.
 \label{eq:maneuver_activity}
\end{equation}
The canonical-case table expresses $J_\psi$ in degrees and $J_U$ in m/s, using the saved control-grid samples through termination. These common measures quantify maneuver changes for all algorithms; they are proxies for maneuvering effort, not actuator effort, fuel use, or a smoothness certificate. 

Tables separate observed counts/point estimates from paired comparisons. The scene is the statistical unit. Binary outcomes use two-sided exact McNemar tests. Holm adjustment covers three algorithm/variant pairs per endpoint and condition in Studies~2--4; Study~5 has one algorithm pair and adjusts across its three conditions for each endpoint. Continuous contrasts use pointwise percentile intervals from 10\,000 paired scene-bootstrap resamples with fixed recorded seeds, retaining matched algorithm records. Contrasts compare the stated means, medians, or quantiles, not uniformly means of scene-wise differences.

For positive-valued performance statistics, the percentage contrast is
\begin{equation}
 \Delta_{\%}(A,B)=100\frac{\theta_A-\theta_B}{\theta_B},
 \qquad \theta_B>0,
 \label{eq:paired_percentage_change}
\end{equation}
where $\theta_A$ and $\theta_B$ are the stated means, medians, or
descriptive extrema. The ratio is recomputed within every paired
bootstrap resample when an interval is reported. Clearance differences
are instead normalized by the fixed ship length,
\begin{equation}
 \Delta_{m,\%L_{pp}}(A,B)=100\frac{\theta_{m,A}-\theta_{m,B}}{L_{pp}},
 \label{eq:paired_clearance_percentage}
\end{equation}
so negative or zero reference margins do not reverse the interpretation
or create an undefined percentage. Binary outcomes are compared in
percentage points. A dash marks an undefined relative percentage when
the reference statistic is zero. Arrival-time contrasts retain
only common collision-free arrivals and state their denominators.
Clearance and timing comparisons retain failed runs where the recorded
metric is available. Marginal binary-outcome intervals use the Wilson method.

Intervals are exploratory, not simultaneous guarantees. Extrema, violations, and misses are descriptive. Canonical cases and failure-selected subsets receive no population-level significance claim. Single executions do not estimate scheduling variability, and challenging scenes are not a calibrated operational population.

\subsection{Study 1: canonical encounters and reference tracking}
\label{sec:study1}
\begin{figure}[!tbp]\centering
\includegraphics[width=\linewidth]{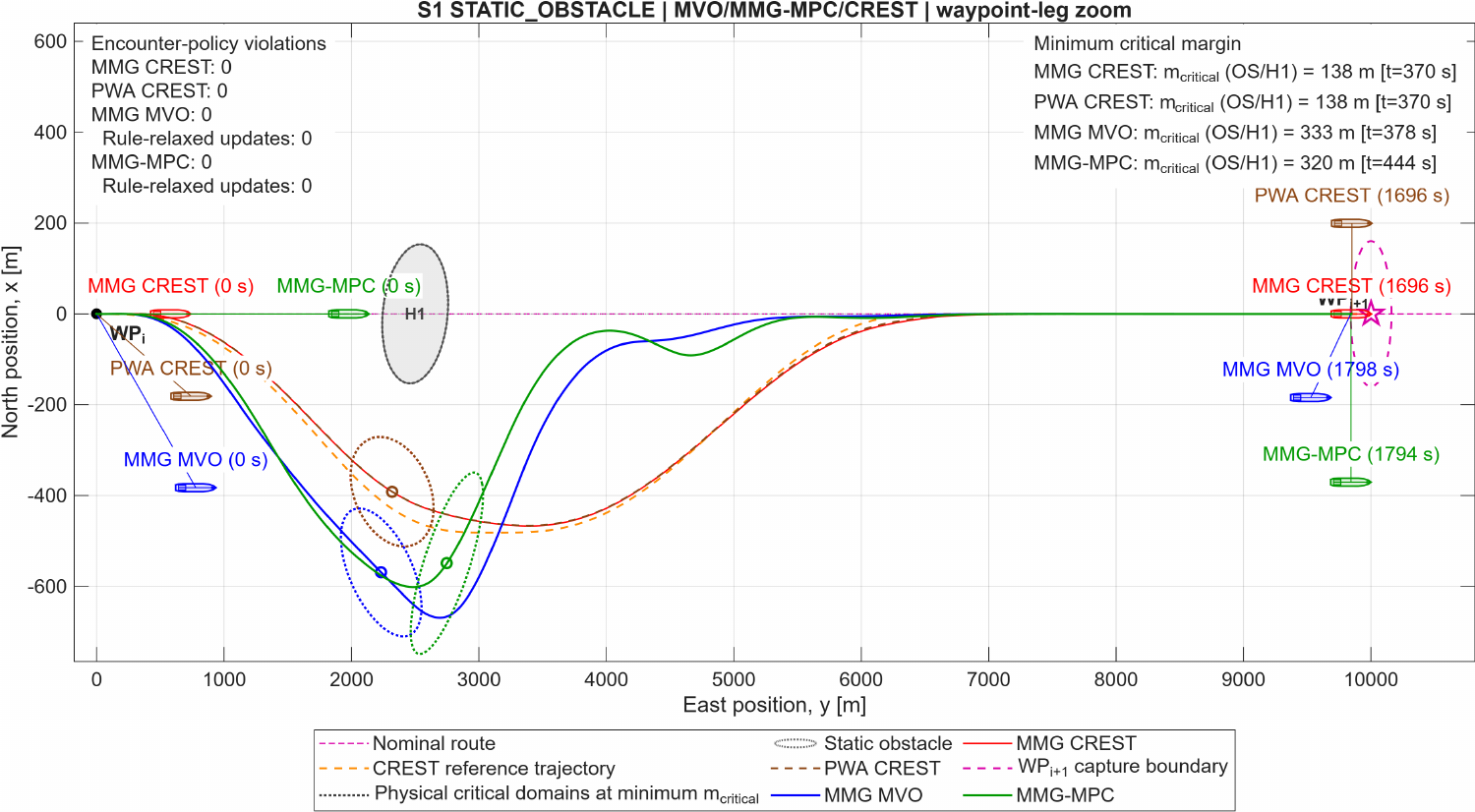}
\caption{Study~1, scenario S1: static-obstacle avoidance. The zoomed waypoint-leg view compares the CREST reference, PWA and MMG CREST responses, and the MMG-executed baselines. Annotations identify each method's minimum critical margin.}\label{fig:study1_s1}
\end{figure}

\begin{figure}[!tbp]\centering
\includegraphics[width=\linewidth]{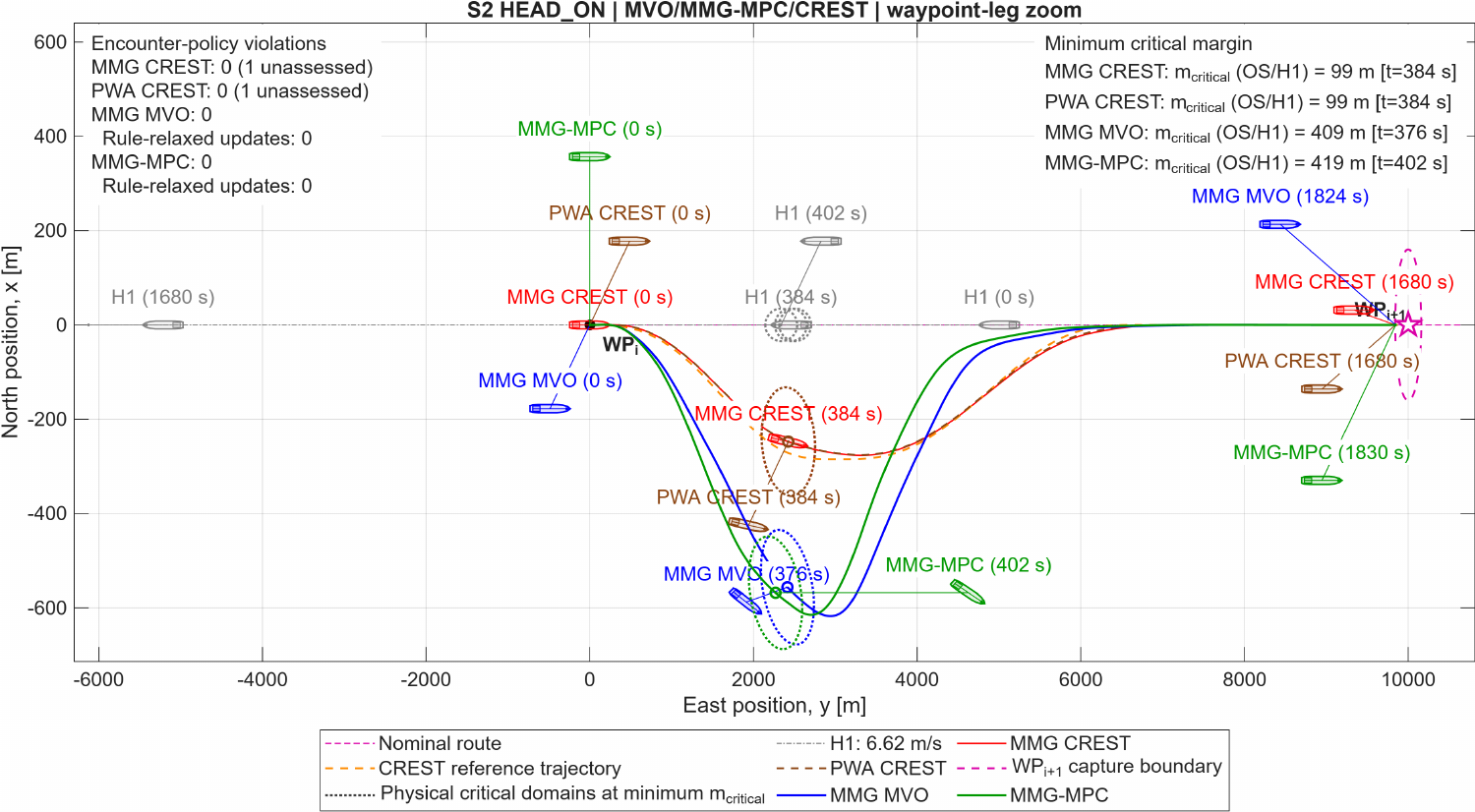}
\caption{Study~1, scenario S2: head-on encounter. The annotated zoom compares the avoidance and recovery paths; no non-compliant maneuver is detected.}\label{fig:study1_s2}
\end{figure}

\begin{figure}[!tbp]\centering
\includegraphics[width=\linewidth]{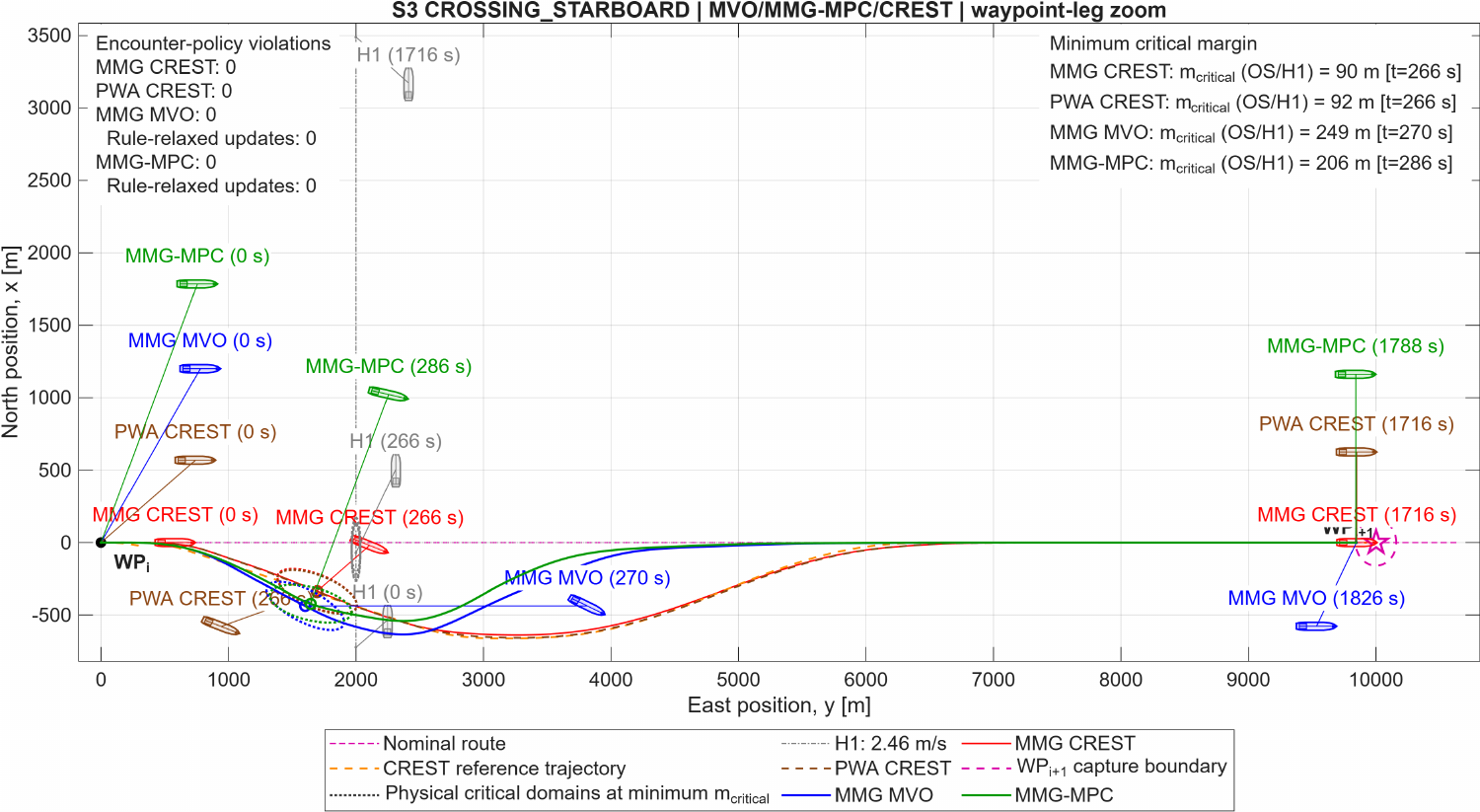}
\caption{Study~1, scenario S3: starboard-crossing encounter. The reference and two CREST responses are shown together with MVO and MMG-MPC; target snapshots identify the closest-encounter configurations.}\label{fig:study1_s3}
\end{figure}

\begin{figure}[!tbp]\centering
\includegraphics[width=\linewidth]{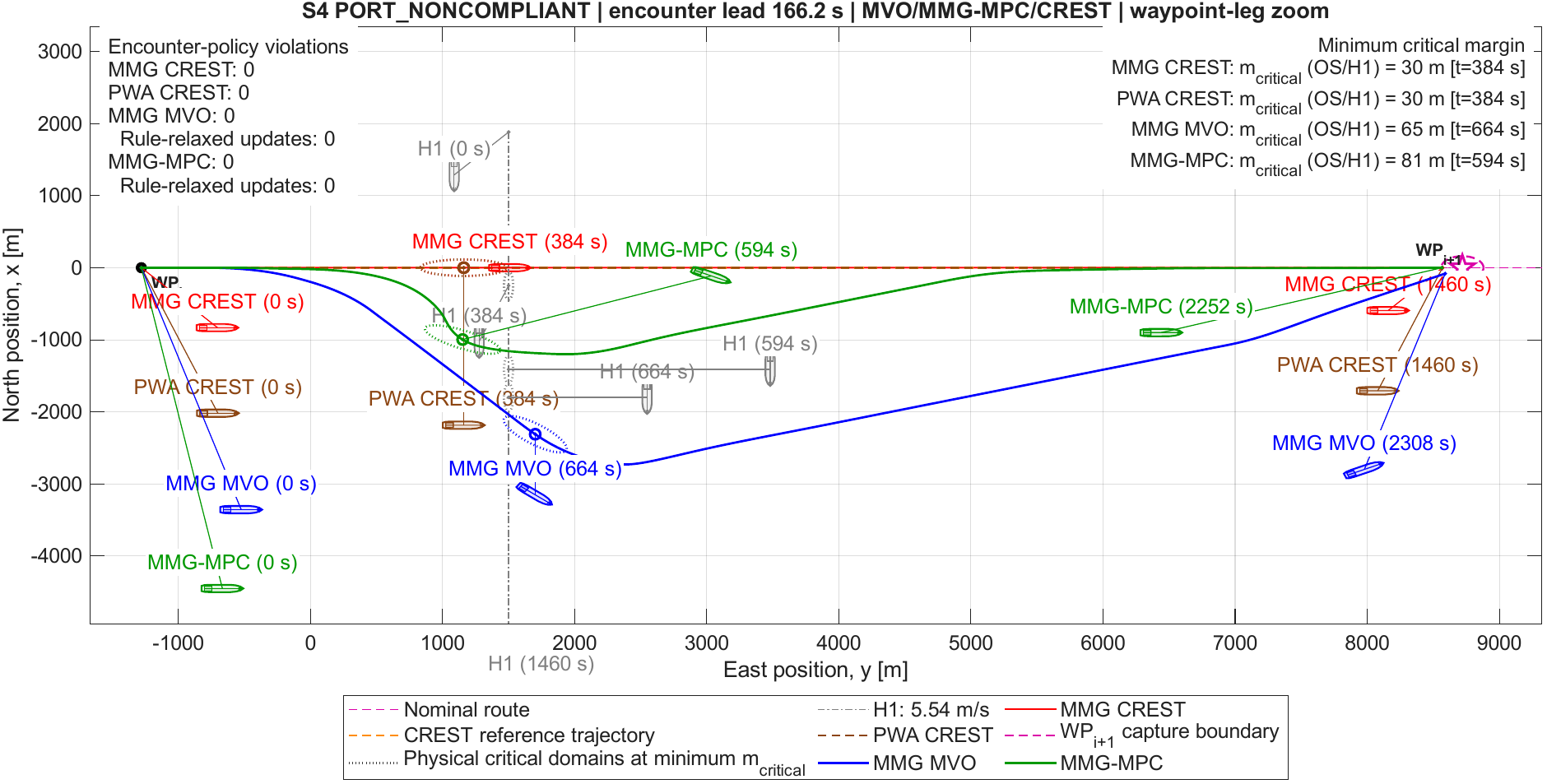}
\caption{Study~1, scenario S4: port-side nonresponse. CREST retains the straight route using speed reduction, whereas the baselines use larger lateral deviations. The associated velocity profiles appear in Fig.~\ref{fig:study1_s4_velocity}.}\label{fig:study1_s4}
\end{figure}

\begin{figure}[!tbp]\centering
\includegraphics[width=\linewidth]{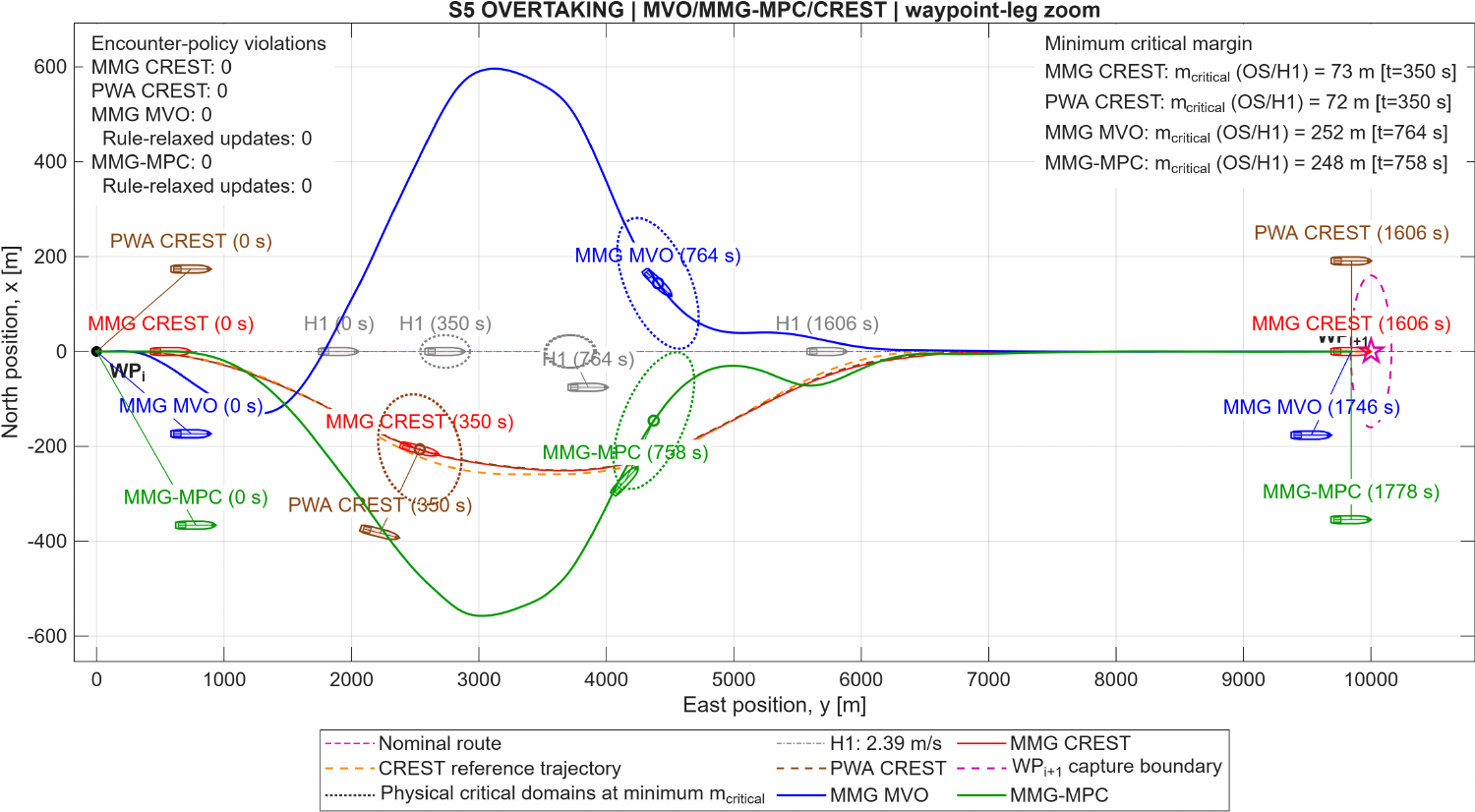}
\caption{Study~1, scenario S5: overtaking encounter. MVO passes on the opposite side from CREST and MMG-MPC; all three runs retain positive critical clearance.}\label{fig:study1_s5}
\end{figure}

\begin{figure}[!tbp]\centering
\includegraphics[width=\linewidth]{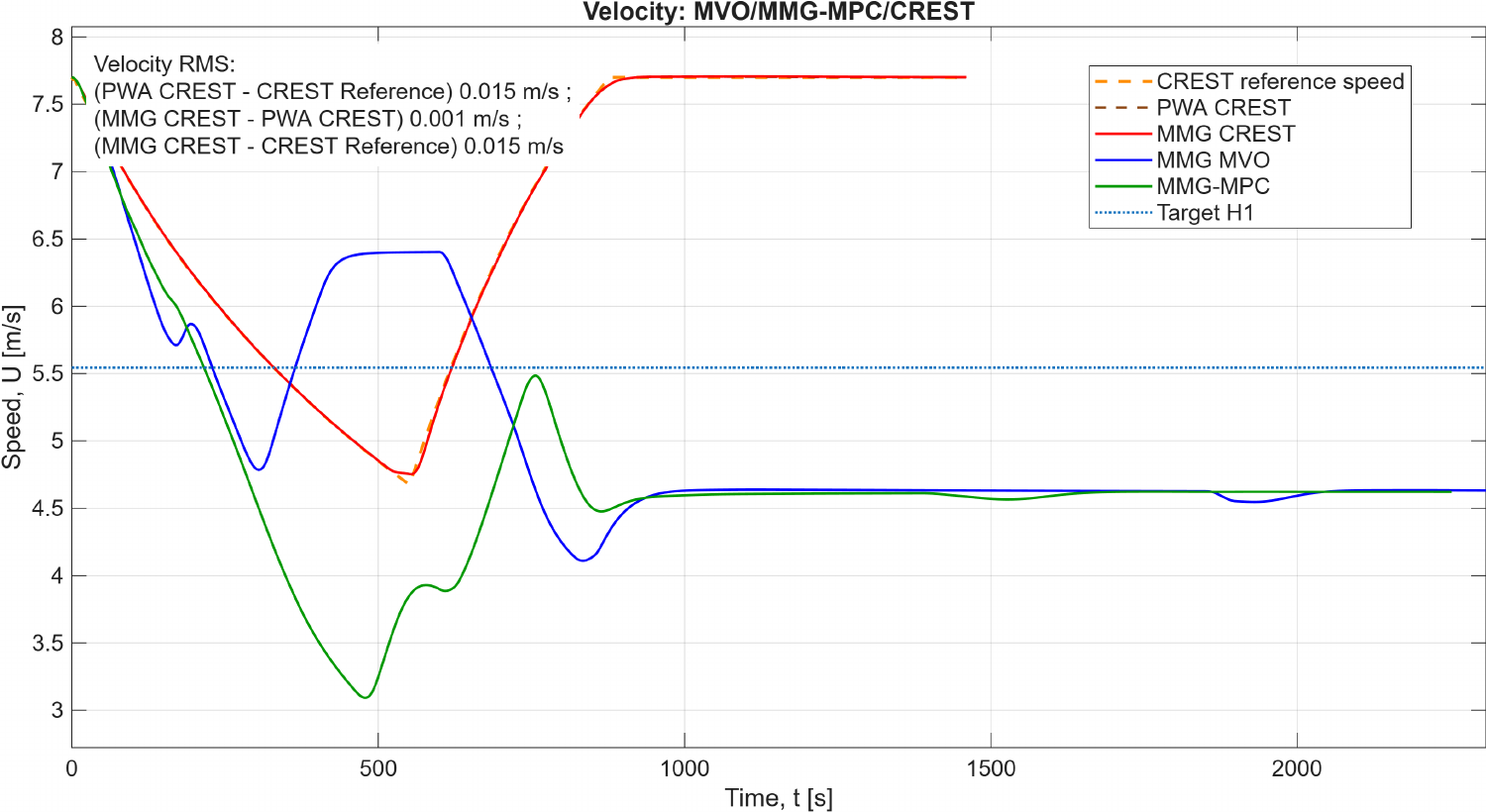}
\caption{Study~1, scenarion S4 velocity profiles. The CREST reference and PWA/MMG responses show speed reduction followed by recovery; MVO and MMG-MPC remain slower for longer. The annotations report velocity RMSE values among the CREST signals.}\label{fig:study1_s4_velocity}
\end{figure}

The five 10~km waypoint-leg cases cover static obstacle (S1), head-on (S2), starboard crossing (S3), port-side nonresponse (S4), and overtaking (S5). Figs.~\ref{fig:study1_s1}--\ref{fig:study1_s5} compare trajectories; Fig.~\ref{fig:study1_s4_velocity} shows S4 speeds.

\paragraph{Tracking and encounter response}
The transient PWA vessel model in
Eq.~\eqref{eq:pwa} and the nonlinear MMG model,
operating under the same controller, produce closely
matching speed responses in these cases, with
RMSE between the two responses ranging from
0.001 to 0.006~m/s. Despite their close agreement, the PWA and MMG
responses exhibit nonzero spatial tracking errors
relative to the reference trajectory, as quantified
in Table~\ref{tab:study1_reference_tracking}; the largest MMG error is 41.54~m in S3. No sampled PWA state leaves its declared plant-bank domain. These observations support consistency in the tested cases, not a tracking certificate.
\begin{table}[!tbp]\centering\small\setlength{\tabcolsep}{4pt}
\caption{Study~1 CREST reference-tracking RMSE relative to the accepted avoidance reference (m). MMG and transient PWA values describe their separate executed responses. Each scenario is a single execution; no inferential interval is assigned.}\label{tab:study1_reference_tracking}
\footnotesize\renewcommand{\arraystretch}{1.12}
\begin{tabularx}{\linewidth}{@{}>{\raggedright\arraybackslash}p{3.8cm}*{2}{>{\centering\arraybackslash}X}@{}}
\toprule
Scenario & MMG & PWA\\\midrule
S1 & 15.29 & 15.19\\
S2 & 9.36 & 9.25\\
S3 & 17.14 & 13.98\\
S4 & 0.011 & 0.020\\
S5 & 7.47 & 7.44\\
\bottomrule\end{tabularx}\end{table}
In S4, CREST retains the route, slows to 4.75~m/s, and recovers approximately 7.7~m/s. PWA--reference, MMG--PWA, and MMG--reference speed RMSE values are 0.015/0.001/0.015~m/s. Arrival is 1460~s versus 2308/2252~s for MVO/MMG-MPC, whose larger deviations and longer low-speed operation retain greater clearance.

\paragraph{Outcomes and computation}
All 15 runs arrive with positive critical clearance and no detected policy violation. CREST is fastest in each case and has lower cumulative heading/speed variation. Mean durations are 1631.6/1900.4/1888.4~s for CREST/MVO/MMG-MPC, giving CREST reductions of 14.1\%/13.6\%. Both baselines retain larger minimum critical margins in every case (Table~\ref{tab:study1_results}). MVO and MMG-MPC use circumscribing circular domains
only for planning checks, whereas CREST retains
oriented elliptical geometry. Execution uses the
nonlinear MMG model, and the reported collision
and critical margins are evaluated using the same
elliptical domains for all algorithms. Motion prediction, planning objectives, and recovery
strategies also differ, so the observed clearance
differences cannot be attributed to a single
mechanism. Differences in maneuver selection are
also evident: in scenario~S5, MVO overtakes on the
opposite side to CREST.

\begin{table}[!tbp]\centering\small\setlength{\tabcolsep}{3pt}
\caption{Study~1 outcomes and maneuvering activity. All runs arrive with positive critical clearance. $m_c,m_q$: minimum collision/critical margins; NC: detected non-compliant maneuvers.}\label{tab:study1_results}
\footnotesize
\begin{tabular}{@{}llrrrrrr@{}}\toprule
Case & Method & $t_f$ (s) & $m_c$ (m) & $m_q$ (m) & $J_\psi$ ($^\circ$) & $J_U$ (m/s) & NC\\\midrule
S1 & CREST & 1696 & 217.7 & 138.0 & 61.7 & 6.13 & 0 \\
S1 & MVO & 1798 & 413.0 & 333.0 & 138.6 & 10.68 & 0 \\
S1 & MMG-MPC & 1794 & 398.4 & 319.6 & 169.0 & 12.57 & 0 \\
S2 & CREST & 1680 & 178.8 & 98.9 & 37.1 & 5.93 & 0 \\
S2 & MVO & 1824 & 488.5 & 408.8 & 95.9 & 8.87 & 0 \\
S2 & MMG-MPC & 1830 & 498.9 & 419.2 & 109.9 & 11.91 & 0 \\
S3 & CREST & 1716 & 171.0 & 90.4 & 81.2 & 5.55 & 0 \\
S3 & MVO & 1826 & 328.5 & 248.7 & 111.4 & 9.60 & 0 \\
S3 & MMG-MPC & 1788 & 287.5 & 205.6 & 112.1 & 11.57 & 0 \\
S4 & CREST & 1460 & 137.0 & 30.1 & 0.0 & 5.91 & 0 \\
S4 & MVO & 2308 & 180.6 & 64.8 & 171.3 & 7.85 & 0 \\
S4 & MMG-MPC & 2252 & 212.9 & 81.2 & 215.9 & 8.34 & 0 \\
S5 & CREST & 1606 & 152.3 & 72.8 & 32.4 & 5.39 & 0 \\
S5 & MVO & 1746 & 338.7 & 252.1 & 173.9 & 10.70 & 0 \\
S5 & MMG-MPC & 1778 & 335.1 & 247.7 & 142.0 & 12.65 & 0 \\\bottomrule\end{tabular}\end{table}
Table~\ref{tab:study1_timing} separates foreground execution from asynchronous planning. MVO has the lowest CPU95/99 in every case; CREST and MMG-MPC have similar quantiles, with their ordering varying by scenario. CREST records eight jobs (six installed/scheduled, two canceled), maximum returned latency 13.349~s, and no planning-deadline miss. All canonical foreground cycles remain below 2~s; the largest is CREST's 1.807~s cycle in S1.
\begin{table}[!tbp]\centering\footnotesize\setlength{\tabcolsep}{4pt}
\caption{Study~1 timing for the executions in Table~\ref{tab:study1_results}. CPU95/99 and CPU$_{\max}$ are foreground wall times (s). $N_j$ counts CREST background jobs, including cancellations; $L_{\max}$ is the maximum returned-job latency (s). Dashes indicate no separate planning process. All 15 executions have zero foreground and all CREST jobs have zero planning-deadline misses. Each case has one execution per algorithm; the results are descriptive.}
\label{tab:study1_timing}
\begin{tabular}{@{}llrrrrr@{}}\toprule
Case & Method & CPU95 & CPU99 & CPU$_{\max}$ & $N_j$ & $L_{\max}$\\\midrule
S1 & CREST & 0.218 & 0.271 & 1.807 & 1 & 13.349\\
S1 & MVO & 0.031 & 0.053 & 0.733 & -- & --\\
S1 & MMG-MPC & 0.213 & 0.250 & 0.308 & -- & --\\
S2 & CREST & 0.194 & 0.233 & 0.699 & 2 & 11.959\\
S2 & MVO & 0.025 & 0.032 & 0.158 & -- & --\\
S2 & MMG-MPC & 0.241 & 0.294 & 0.411 & -- & --\\
S3 & CREST & 0.223 & 0.287 & 0.816 & 3 & 9.688\\
S3 & MVO & 0.026 & 0.035 & 0.127 & -- & --\\
S3 & MMG-MPC & 0.227 & 0.243 & 0.355 & -- & --\\
S4 & CREST & 0.255 & 0.317 & 0.591 & 1 & 3.789\\
S4 & MVO & 0.032 & 0.048 & 0.073 & -- & --\\
S4 & MMG-MPC & 0.246 & 0.336 & 0.610 & -- & --\\
S5 & CREST & 0.181 & 0.252 & 0.773 & 1 & 9.755\\
S5 & MVO & 0.030 & 0.043 & 0.076 & -- & --\\
S5 & MMG-MPC & 0.217 & 0.282 & 0.629 & -- & --\\
\bottomrule\end{tabular}\end{table}

\subsection{Study 2: paired multi-hazard encounters}
\label{sec:study2}
\paragraph{Scenarios and protocol}
The algorithms share 30 scenes (seeds 1000--1029), each with three targets and one obstacle. Ten scenes represent each of compound timing, constrained passage, and late compound encounters. Even/odd seeds use sinusoidal/straight OS routes; sinusoidal amplitudes are $0.6L_{pp}$--$1.1L_{pp}$ with two or three half-waves. Targets combine head-on, starboard-crossing, and port-side nonresponse roles, randomized placement, and speeds $0.8U_0$--$1.35U_0$. Motion is prescribed and nonreactive, with probability 0.35 of sinusoidal target motion.

Offline screening checks initial separation, target--target/obstacle geometry, and overlapping nominal-route threats including a collision-domain conflict. A separate nonlinear offset-route witness supports finite feasibility, without certifying compliance or robustness. Scene selection is independent of evaluated outcomes; planners receive current target states and constant-velocity forecasts, without future replay.

\paragraph{Outcomes, clearance, and route deviation}
Tables~\ref{tab:study2_outcomes} and~\ref{tab:study2_comparison} give point estimates and paired contrasts. After adjustment for multiple comparisons, no
statistically significant differences in arrival
or collision rates are detected at the 5\% level.
This does not demonstrate equivalent safety.
Even with no observed collisions in 30 scenes,
the Wilson 95\% confidence interval extends
from 0 to 11.4\%, indicating substantial uncertainty
in the underlying collision probability.
\begin{table}[!tbp]
\centering
\small
\setlength{\tabcolsep}{4pt}
\caption{Study~2 outcomes and point estimates, 30 scenes
per algorithm. Arrival-time means use 29/27/30
collision-free arrivals for CREST/MVO/MMG-MPC.
Clearance and nominal-route RMSE summaries include failed runs. RMSE entries are means of the 30 per-run values.}
\label{tab:study2_outcomes}
\footnotesize
\begin{tabularx}{\linewidth}{
@{}>{\raggedright\arraybackslash}p{4.5cm}
*{3}{>{\centering\arraybackslash}X}@{}}
\toprule
Measure & CREST & MVO & MMG-MPC\\
\midrule
Arrivals
& 29 (96.7\%) & 27 (90.0\%) & 30 (100.0\%)\\
Collision runs
& 1 (3.3\%) & 2 (6.7\%) & 0 (0.0\%)\\
Critical-clearance loss
& 9 (30.0\%) & 5 (16.7\%) & 0 (0.0\%)\\
Mean arrival time (s)
& 1901.7 & 2154.4 & 2030.5\\
Mean nominal-route RMSE (m) & 474.4 & 946.1 & 674.8\\
Median critical margin (m)
& 34.3 & 171.3 & 134.0\\
Median collision margin (m)
& 132.8 & 275.0 & 261.0\\
Minimum collision margin (m)
& -1.10 & -0.49 & 99.54\\
Minimum critical margin (m)
& -101.55 & -79.56 & 2.52\\
Detected violations
& 1 & 0 & 0\\
\bottomrule
\end{tabularx}
\end{table}
\begin{table}[!tbp]
\centering
\small
\setlength{\tabcolsep}{4pt}
\caption{Study~2 paired comparisons. Arrival time and mean nominal-route RMSE are percentage changes relative to the second algorithm. Route RMSE uses all 30 paired scenes. Clearance differences are percentages of $L_{pp}=320$~m, retaining all 30 scenes. Binary outcomes are percentage-point differences (pp), with Holm-adjusted exact McNemar $p$-values in parentheses. Brackets give pointwise paired-bootstrap 95\% intervals; $n$ denotes common collision-free arrivals. Negative values mean a smaller first-algorithm statistic.}\label{tab:study2_comparison}
\footnotesize
\renewcommand{\arraystretch}{1.12}
\begin{tabularx}{\linewidth}{@{}>{\raggedright\arraybackslash}p{3.8cm}*{3}{>{\centering\arraybackslash}X}@{}}
\toprule
Measure & \shortstack{CREST vs. MVO} & \shortstack{CREST vs. MMG-MPC} & \shortstack{MVO vs. MMG-MPC}\\\midrule
Arrival rate (pp) & \shortstack{$+6.7$\\$(1.0000)$} & \shortstack{$-3.3$\\$(1.0000)$} & \shortstack{$-10.0$\\$(0.7500)$}\\
Collision rate (pp) & \shortstack{$-3.3$\\$(1.0000)$} & \shortstack{$+3.3$\\$(1.0000)$} & \shortstack{$+6.7$\\$(1.0000)$}\\
Critical-clearance-loss rate (pp) & \shortstack{$+13.3$\\$(0.3877)$} & \shortstack{$+30.0$\\$(0.0117)$} & \shortstack{$+16.7$\\$(0.1250)$}\\
\midrule
Mean arrival time (\%) & \shortstack{$-11.2$\\$[-20.9,-1.4]$\\$n=27$} & \shortstack{$-6.6$\\$[-15.1,2.7]$\\$n=29$} & \shortstack{$+5.7$\\$[-7.3,20.0]$\\$n=27$}\\
Mean nominal-route RMSE change (\%) & \shortstack{$-49.9$\\$[-65.7,-30.5]$} & \shortstack{$-29.7$\\$[-48.5,-6.0]$} & \shortstack{$+40.2$\\$[11.9,77.7]$}\\
Median critical-margin change (\% $L_{pp}$) & \shortstack{$-42.8$\\$[-63.6,-5.2]$} & \shortstack{$-31.2$\\$[-43.3,-23.4]$} & \shortstack{$+11.7$\\$[-24.2,31.2]$}\\
Median collision-margin change (\% $L_{pp}$) & \shortstack{$-44.4$\\$[-71.6,-16.1]$} & \shortstack{$-40.0$\\$[-52.1,-33.2]$} & \shortstack{$+4.4$\\$[-23.9,30.7]$}\\
\bottomrule\end{tabularx}
\end{table}
On common successful scenes, CREST reduces mean duration by 11.2\% against MVO (95\% interval [1.4,20.9]\%, 27 pairs) and 6.6\% against MMG-MPC ([-2.7,15.1]\%, 29 pairs). Only the first contrast excludes zero. Mean nominal-route RMSE is 474.4/946.1/674.8~m; CREST's contrasts are -49.9\%/-29.7\%. These measure deliberate excursions and failed-run portions, not reference-tracking accuracy or safety.

CREST has lower median critical/collision margins than both baselines; all four pointwise intervals exclude zero. Critical-clearance losses are 9/5/0, with adjusted $p=0.0117$ for CREST--MMG-MPC. Collision-margin fifth percentiles are 15.5~m for CREST and 183.8~m for MMG-MPC. Conditional speed benefits therefore coexist with reduced reserve, without isolating model, geometry, tuning, or feedback effects.

\begin{figure}[!tbp]
\centering
\includegraphics[width=\linewidth]
{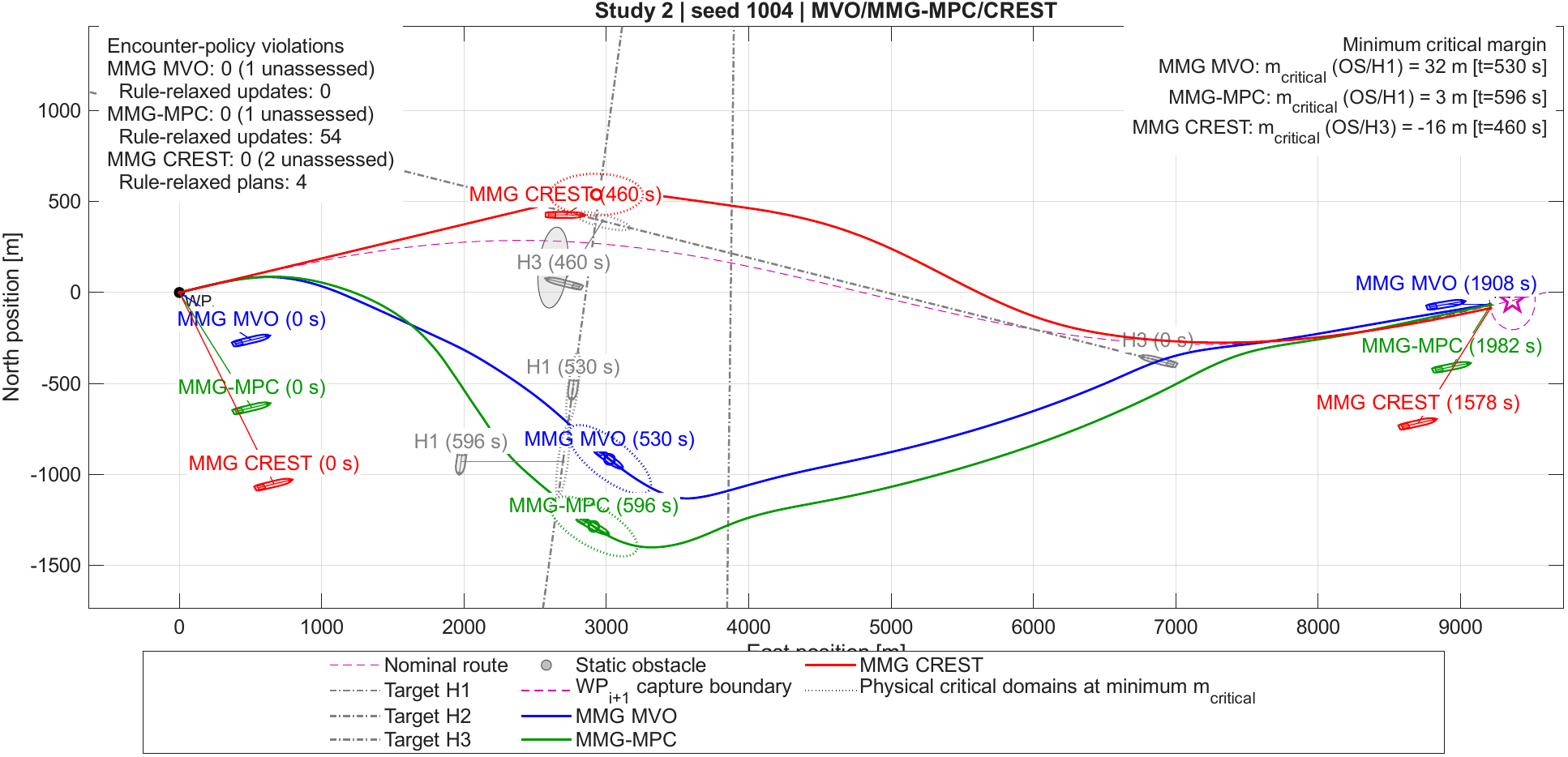}
\caption{Study~2, seed~1004: CREST, MVO, and MMG-MPC
trajectories with the nominal route, moving targets,
and critical-domain annotations. All methods reach
the waypoint; CREST temporarily loses critical clearance.}
\label{fig:study2_1004_path}
\end{figure}

\begin{figure}[!tbp]
\centering
\includegraphics[width=\linewidth]
{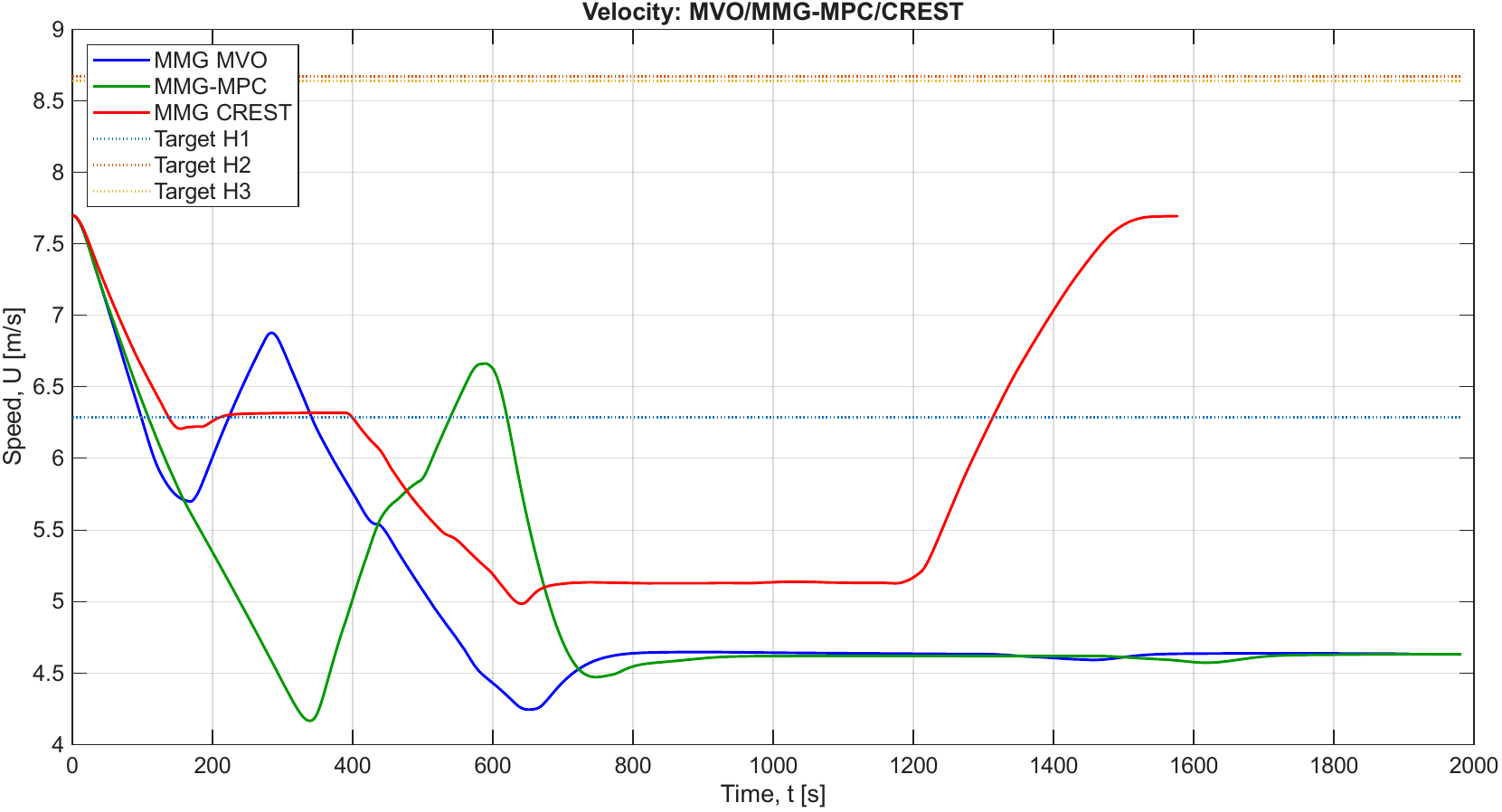}
\caption{Study~2, seed~1004: executed OS speeds and
target speeds for H1--H3. CREST recovers toward nominal
speed earlier than the baselines.}
\label{fig:study2_1004_velocity}
\end{figure}

\begin{figure}[!tbp]
\centering
\includegraphics[width=\linewidth]
{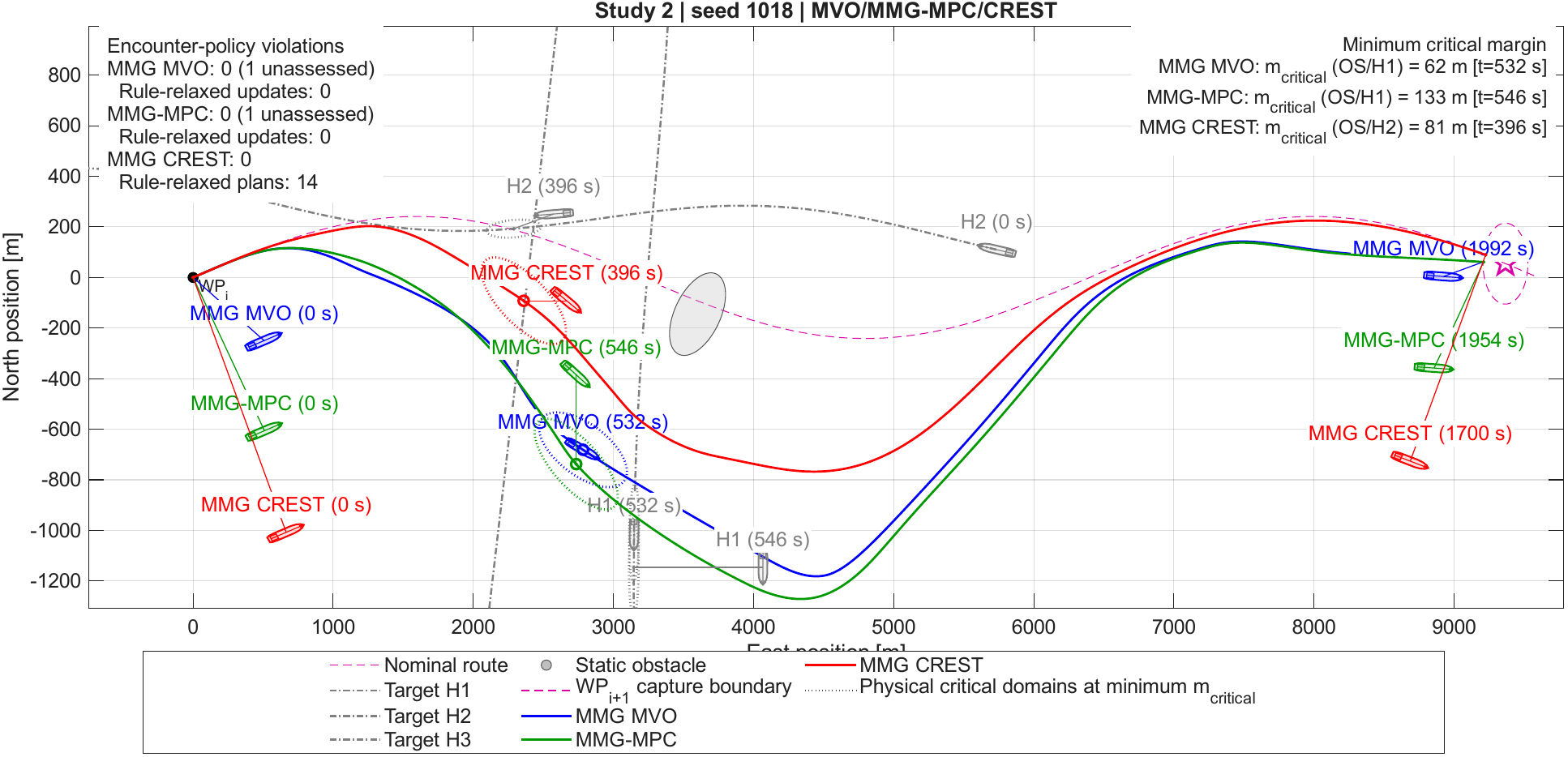}
\caption{Study~2, seed~1018: CREST, MVO, and MMG-MPC
trajectories. All methods retain positive critical
clearance; CREST follows a smaller southward excursion
and arrives earlier.}
\label{fig:study2_1018_path}
\end{figure}

\begin{figure}[!tbp]
\centering
\includegraphics[width=\linewidth]
{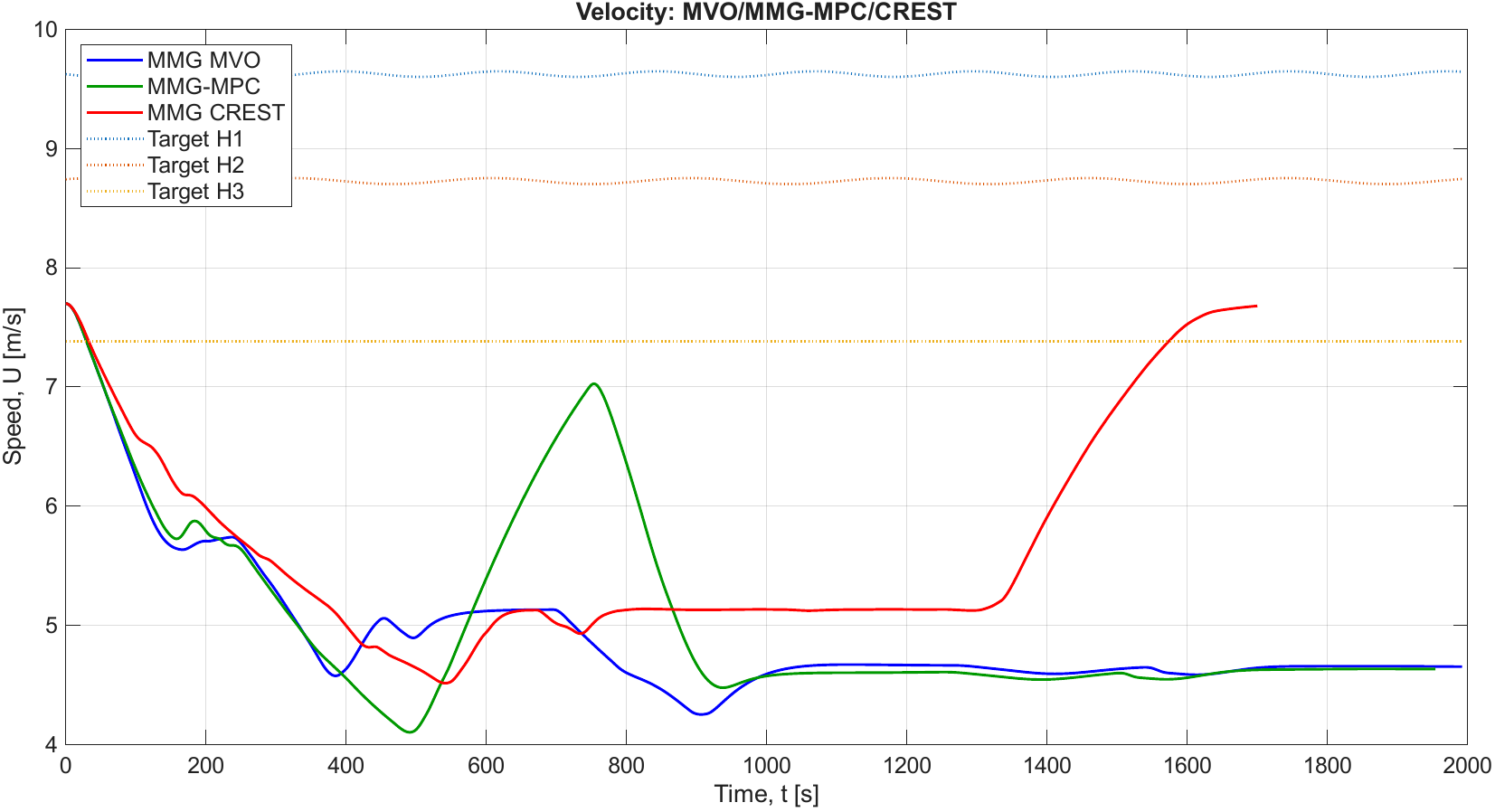}
\caption{Study~2, seed~1018: executed OS speeds and
target speeds for H1--H3. CREST accelerates toward
nominal speed during the final passage.}
\label{fig:study2_1018_velocity}
\end{figure}

\paragraph{Illustrative executions}
Figs.~\ref{fig:study2_1004_path}--\ref{fig:study2_1018_velocity} show executions corresponding to seeds 1004 and 1018. In seed~1004, CREST/MVO/MMG-MPC arrive at 1578/1908/1982~s; approximate critical minima are $-16$/32/3~m, with positive collision clearance. In seed~1018, arrivals are 1700/1992/1954~s and critical minima approximately 81/62/133~m. CREST makes a smaller southward excursion in the latter case and recovers speed earlier in both.

\paragraph{Computation and activation}
Table~\ref{tab:study2_timing} combines observed foreground timing, paired comparisons, and CREST background planning.

\begin{table}[!tbp]\centering\footnotesize\setlength{\tabcolsep}{4pt}
\caption{Study~2 foreground timing for 30 paired scenes. CPU95/99 are medians of per-run quantiles; CPU$_{\max}$ is the largest cycle, and misses exceed 2~s. Comparisons are percentages relative to the second algorithm [pointwise paired-bootstrap 95\% intervals]. Maximum-cycle contrasts are descriptive; zero misses give undefined percentages (--). Foreground timing includes simulated propagation without pooling cycles. Panel~C reports separate CREST background jobs and their maximum returned latency; planning and foreground times overlap.}
\label{tab:study2_timing}\label{tab:study2_timing_comparison}
\renewcommand{\arraystretch}{1.12}
\begin{tabularx}{\linewidth}{@{}>{\raggedright\arraybackslash}p{3.8cm}*{3}{>{\centering\arraybackslash}X}@{}}
\toprule
\multicolumn{4}{@{}l}{\textit{A. Observed timing}}\\
Measure & CREST & MVO & MMG-MPC\\\midrule
CPU95 (s) & 0.170 & 0.090 & 0.265\\
CPU99 (s) & 0.276 & 0.133 & 0.333\\
CPU$_{\max}$ (s) & 1.139 & 0.551 & 1.714\\
Deadline misses & 0 & 0 & 0\\
\midrule
\multicolumn{4}{@{}l}{\textit{B. Paired percentage comparisons}}\\
Measure & \shortstack{CREST vs. MVO} & \shortstack{CREST vs. MMG-MPC} & \shortstack{MVO vs. MMG-MPC}\\\midrule
CPU95 (\%) & \shortstack{$+89.6$\\$[45.7,130.5]$} & \shortstack{$-35.7$\\$[-46.8,-24.7]$} & \shortstack{$-66.1$\\$[-69.9,-60.6]$}\\
CPU99 (\%) & \shortstack{$+107.7$\\$[52.4,152.6]$} & \shortstack{$-17.1$\\$[-26.4,-1.6]$} & \shortstack{$-60.1$\\$[-64.1,-46.3]$}\\
CPU$_{\max}$ (\%) & +106.8 & -33.5 & -67.9\\
Deadline misses (\%) & -- & -- & --\\
\midrule
\multicolumn{4}{@{}l}{\textit{C. CREST background planning}}\\
 & Submitted & Returned & Canceled\\
Jobs & 383 & 373 & 10\\
Maximum latency (s) & \multicolumn{3}{c}{32.124}\\
Planning-deadline misses & \multicolumn{3}{c}{31}\\
\bottomrule\end{tabularx}\end{table}

MVO has the lowest foreground cost. CREST's CPU95 and CPU99 are respectively 89.6\% and 107.7\% higher than MVO's, but 35.7\% and 17.1\% lower than MMG-MPC's; all corresponding intervals exclude zero. Every recorded cycle is below 2~s, with CREST's maximum at 1.139~s. These observations characterize the tested executions, not a hard real-time guarantee.

Of 383 CREST jobs, 373 return and ten are canceled. Maximum latency is 32.124~s, with 31 deadline misses across ten runs. Across 266 activations, minimum collision/critical margins are 41.41/$-37.04$~m; none has nonpositive collision margin and seven have nonpositive critical margin. Activation checks do not guarantee subsequent clearance. One CREST policy violation is detected, versus none for either baseline.

\subsection{Study 3: event-request and design-speed ablations}
\label{sec:study3}
CREST algorithm and two one-factor variants run once on each Study~2 scene, giving 90 runs with matching scene definitions. CREST provides a fresh within-study control.

The periodic variant adds replacement requests at intervals of at least 20~s during unresolved encounters, without overlapping pending jobs. Ordinary events, commitment, release, activation checks, and job time budgets remain. 

The fixed-speed variant restricts avoidance search to the admissible level nearest $0.65U_0$; reachable transitions, local constraints, braking, recovery, feedback, and preview remain active. It does not impose constant executed speed.

Tables~\ref{tab:study3_timing} and~\ref{tab:study3_timing_comparison} show CREST reaches all 30 goals, compared with 27 for periodic requests (two collisions and one missed capture window) and 26 for fixed speed (four collisions). Arrival contrasts against CREST are not resolved after adjustment ($p=0.500$ and $0.375$).

The separate CREST evaluation in Study~2 records
29 arrivals: seed~1012 collides in that study but
reaches the goal in Study~3. Because asynchronous
planning operates within wall-clock time budgets,
variations in operating system scheduling and
competing workload may affect candidate completion
and activation, potentially contributing to the
different outcomes.

Periodic requests increase jobs from 393 to 1878 (4.8-fold), replacements from 304 to 1642, and mean returned-job computation from 73.1 to 133.2~s per run. CREST is 2.9\% faster on 27 common arrivals (95\% interval [-0.8,6.9]\%), an unresolved benefit. On 26 common arrivals it is 8.8\% slower than fixed speed ([6.2,11.3]\%), excluding the latter's four collisions. CREST still loses critical clearance in 11 scenes.

Periodic requests reduce mean reference-tracking RMSE but increase peak error to 180.0~m, versus 78.2/127.2~m for full/fixed. Nominal-route RMSE is 444.4/569.1/394.5~m, showing that lower reference error need not mean smaller route excursions. All summaries retain failed-run portions. The timing panels in Tables~\ref{tab:study3_timing} and~\ref{tab:study3_timing_comparison} show lower CPU95 for periodic requests than CREST, but no resolved CPU99 difference. This lower foreground quantile coexists with substantially more background jobs. Foreground maxima are 2.552/1.041/1.035~s; only CREST has an overrun. Planning maxima are 32.122/32.122/32.178~s, with 36/49/36 deadline misses.

The ablations support event-driven requests without extra periodic searches and expose a conditional safety--duration trade-off in speed selection.

\begin{table}[!tbp]\centering\small\setlength{\tabcolsep}{4pt}
\caption{Study~3 outcomes, tracking, and timing, 30 scenes per variant. Arrival-time means use 30/27/26 collision-free arrivals for CREST/periodic/fixed. Nominal-route RMSE, reference-tracking RMSE, and planning-job summaries include all runs; RMSE entries are means. CPU95/99 are medians of per-run foreground quantiles; CPU$_{\max}$ and planning latency are observed maxima. Misses and job counts include failed runs; foreground and background times overlap.}\label{tab:study3_results}\label{tab:study3_timing}
\begin{tabularx}{\linewidth}{@{}>{\raggedright\arraybackslash}p{3.8cm}*{3}{>{\centering\arraybackslash}X}@{}}\toprule
Measure & CREST & Periodic ablation & Fixed velocity ablation\\\midrule
Arrivals & 30 (100.0\%) & 27 (90.0\%) & 26 (86.7\%)\\
Collision runs & 0 (0.0\%) & 2 (6.7\%) & 4 (13.3\%)\\
Critical-clearance loss & 11 (36.7\%) & 9 (30.0\%) & 10 (33.3\%)\\
Mean arrival time (s) & 1866.8 & 1926.4 & 1737.9\\
Mean nominal-route RMSE (m) & 444.4 & 569.1 & 394.5\\
Mean reference-tracking RMSE (m) & 23.2 & 17.8 & 22.2\\
Detected violations & 1 & 0 & 3\\
\midrule\multicolumn{4}{@{}l}{\textit{Foreground execution}}\\
CPU95 (s) & 0.212 & 0.185 & 0.222\\
CPU99 (s) & 0.278 & 0.288 & 0.284\\
CPU$_{\max}$ (s) & 2.552 & 1.041 & 1.035\\
Cycles exceeding 2~s & 1 & 0 & 0\\
\midrule\multicolumn{4}{@{}l}{\textit{Background planning}}\\
Mean jobs/run & 13.1 & 62.6 & 12.5\\
Maximum latency (s) & 32.122 & 32.122 & 32.178\\
Planning-deadline misses & 36 & 49 & 36\\
\bottomrule\end{tabularx}\end{table}

\begin{table}[!tbp]\centering\footnotesize\setlength{\tabcolsep}{4pt}
\caption{Study~3 paired variant comparisons. Continuous entries are percentage changes relative to the second variant [pointwise paired-bootstrap 95\% interval]. Arrival time uses $n$ common collision-free arrivals; RMSE, job-count, and CPU95/99 comparisons use all 30 scenes; CPU95/99 compare medians of per-run quantiles. Binary entries are percentage-point differences (pp), with exact McNemar $p$-values Holm-adjusted across the three pairs for each endpoint.}\label{tab:study3_timing_comparison}
\footnotesize
\renewcommand{\arraystretch}{1.12}
\begin{tabularx}{\linewidth}{@{}>{\raggedright\arraybackslash}p{3.8cm}*{3}{>{\centering\arraybackslash}X}@{}}
\toprule
Measure & \shortstack{CREST vs. \\Periodic ablation} & \shortstack{CREST vs. \\Fixed velocity ablation} & \shortstack{Periodic ablation vs. \\Fixed velocity ablation}\\\midrule
Arrival rate (pp) & \shortstack{$+10.0$\\$(0.5000)$} & \shortstack{$+13.3$\\$(0.3750)$} & \shortstack{$+3.3$\\$(1.0000)$}\\
Collision rate (pp) & \shortstack{$-6.7$\\$(1.0000)$} & \shortstack{$-13.3$\\$(0.3750)$} & \shortstack{$-6.7$\\$(1.0000)$}\\
Critical-clearance-loss rate (pp) & \shortstack{$+6.7$\\$(1.0000)$} & \shortstack{$+3.3$\\$(1.0000)$} & \shortstack{$-3.3$\\$(1.0000)$}\\
\midrule
Mean arrival time (\%) & \shortstack{$-2.9$\\$[-6.9,0.8]$\\$n=27$} & \shortstack{$+8.8$\\$[6.2,11.3]$\\$n=26$} & \shortstack{$+11.7$\\$[7.2,17.0]$\\$n=24$}\\
Mean nominal-route RMSE change (\%) & \shortstack{$-21.9$\\$[-37.9,-3.6]$} & \shortstack{$+12.7$\\$[-6.4,35.3]$} & \shortstack{$+44.3$\\$[12.6,86.8]$}\\
Mean reference-tracking RMSE change (\%) & \shortstack{$+29.8$\\$[1.0,64.8]$} & \shortstack{$+4.2$\\$[-7.3,18.4]$} & \shortstack{$-19.7$\\$[-38.0,3.6]$}\\
Mean planning jobs/run (\%) & \shortstack{$-79.1$\\$[-83.7,-73.4]$} & \shortstack{$+4.8$\\$[-10.2,24.3]$} & \shortstack{$+400.8$\\$[283.3,568.0]$}\\
CPU95 change (\%) & \shortstack{$+14.6$\\$[1.6,70.6]$} & \shortstack{$-4.1$\\$[-17.6,5.0]$} & \shortstack{$-16.3$\\$[-44.4,-5.3]$}\\
CPU99 change (\%) & \shortstack{$-3.4$\\$[-11.3,9.5]$} & \shortstack{$-2.2$\\$[-13.3,12.9]$} & \shortstack{$+1.3$\\$[-10.8,9.5]$}\\
\bottomrule\end{tabularx}\end{table}

\subsection{Study 4: comparative robustness}
\label{sec:study4}
CREST, MVO, and MMG-MPC each run once on the 30 scenes
used in Studies~2--3 under nominal execution (N), model
mismatch (M), and an unexpected target turn (T), giving
270 runs with fresh within-study nominal controls.
Runs execute sequentially with MEX enabled and
separate-process CREST planning. All planners use
current-state constant-velocity target forecasts
without future replay.

Mismatch applies independent seeded uniform factors in
$[0.9,1.1]$ to execution-model lateral hull force, hull
yaw moment, straight resistance, and rudder lift, using
identical factors across algorithms for each scene.
Prediction, CREST design, gains, and capabilities remain
nominal. The target-turn test changes the first target's
heading by $+10^\circ$ at 300~s, reached by every run,
while retaining its speed history and propagating the
new direction. This kinematic test does not model target
actuators, establish post-turn feasibility, or represent
calibrated operational uncertainty.

\paragraph{Outcomes and paired comparisons}
Tables~\ref{tab:study4_outcomes}
and~\ref{tab:study4_comparison} summarize the outcomes
and paired contrasts. MMG-MPC completes all 90 missions
without collision, with critical-clearance loss in two
mismatch cases. CREST's non-arrivals are all collisions;
MVO additionally has one time-limit failure in each of
N and T. All summaries agree with individual records.
No arrival or collision contrast is significant at
5\% after Holm adjustment ($p=0.7500$ or $1.0000$),
which does not establish equivalent safety.

On common collision-free arrivals, CREST has shorter
mean duration than MVO in every condition; the
corresponding pointwise intervals exclude zero.
Against MMG-MPC, the duration contrast excludes zero
only under mismatch. CREST has more critical-clearance
losses than MMG-MPC in all three conditions and than
MVO under target turns at the adjusted 5\% level.

\begin{table}[!tbp]
\centering
\footnotesize
\setlength{\tabcolsep}{4pt}
\caption{Study~4 observed results, 30 scenes per algorithm
and condition. N: nominal; M: model mismatch; T: target
turn. Panel~A gives arrivals, collisions (C),
critical-clearance losses (Q), mean time among
collision-free arrivals, and detected non-compliant
maneuvers (NC). Panel~B gives mean per-run nominal-route
RMSE and quantiles of per-run minimum margins (m),
including failures through termination. Quantiles use
linear interpolation. Route RMSE includes intentional
avoidance and does not measure reference-tracking accuracy.}
\label{tab:study4_outcomes}
\label{tab:study4_rms}
\label{tab:clearance_quantiles}
\begin{tabular}{@{}llrrrrr@{}}
\toprule
\multicolumn{7}{@{}l}{\textit{A. Mission outcomes}}\\
Method & Test & Arrivals & C & Q & Time (s) & NC\\
\midrule
CREST   & N & 28 (93.3\%)  & 2 & 11 & 1899.1 & 1\\
CREST   & M & 30 (100.0\%) & 0 & 11 & 1834.3 & 2\\
CREST   & T & 27 (90.0\%)  & 3 & 10 & 1841.5 & 2\\
MVO     & N & 27 (90.0\%)  & 2 & 5  & 2154.4 & 0\\
MVO     & M & 30 (100.0\%) & 0 & 4  & 2166.9 & 0\\
MVO     & T & 27 (90.0\%)  & 2 & 2  & 2487.6 & 1\\
MMG-MPC & N & 30 (100.0\%) & 0 & 0  & 2030.5 & 0\\
MMG-MPC & M & 30 (100.0\%) & 0 & 2  & 2062.1 & 0\\
MMG-MPC & T & 30 (100.0\%) & 0 & 0  & 1939.9 & 0\\
\bottomrule
\end{tabular}

\par\smallskip
\begin{tabular}{@{}llrrrrr@{}}
\toprule
\multicolumn{7}{@{}l}{
\textit{B. Route deviation and clearance (m)}}\\
 & & & \multicolumn{2}{c}{Critical margin}
     & \multicolumn{2}{c}{Collision margin}\\
Method & Test & Route RMSE & 5th pct. & Median
       & 5th pct. & Median\\
\midrule
CREST   & N & 481.9  & -94.2 & 27.2  & 5.8   & 132.5\\
CREST   & M & 425.5  & -93.6 & 14.7  & 12.4  & 121.5\\
CREST   & T & 368.4  & -85.8 & 46.0  & -0.3  & 141.4\\
MVO     & N & 946.1  & -75.6 & 171.3 & 25.3  & 275.0\\
MVO     & M & 932.8  & -54.1 & 78.7  & 63.7  & 197.3\\
MVO     & T & 1157.2 & -33.4 & 218.0 & 65.5  & 337.4\\
MMG-MPC & N & 674.8  & 51.7  & 134.0 & 183.8 & 261.0\\
MMG-MPC & M & 743.1  & 11.5  & 150.8 & 144.2 & 268.1\\
MMG-MPC & T & 695.2  & 36.4  & 139.6 & 168.7 & 268.2\\
\bottomrule
\end{tabular}
\end{table}

\begin{table}[!tbp]
\centering
\footnotesize
\setlength{\tabcolsep}{4pt}
\caption{Study~4 paired comparisons within each condition.
Critical-clearance loss is a first-minus-second difference
in percentage points (pp), with exact McNemar $p$-values
Holm-adjusted across the three pairs. Time and nominal-route
RMSE are percentage changes relative to the second algorithm
[pointwise paired-bootstrap 95\% intervals]. Time uses $n$
common collision-free arrivals; RMSE uses all 30 scenes.
Arrival and collision tests are summarized in the text.}
\label{tab:study4_comparison}
\label{tab:study4_rms_comparison}
\renewcommand{\arraystretch}{1.12}
\begin{tabularx}{\linewidth}{
@{}>{\raggedright\arraybackslash}p{3.5cm}
*{3}{>{\centering\arraybackslash}X}@{}}
\toprule
Test / pair & Critical loss (pp) & Time (\%)
            & Route RMSE (\%)\\
\midrule
N / CREST--MVO
& \shortstack{$+20.0$\\$(0.1460)$}
& \shortstack{$-10.9$\\$[-21.1,-0.9]$\\$n=26$}
& \shortstack{$-49.1$\\$[-65.0,-29.6]$}\\
N / CREST--MMG-MPC
& \shortstack{$+36.7$\\$(0.0029)$}
& \shortstack{$-6.7$\\$[-15.7,2.7]$\\$n=28$}
& \shortstack{$-28.6$\\$[-49.0,-3.0]$}\\
N / MVO--MMG-MPC
& \shortstack{$+16.7$\\$(0.1250)$}
& \shortstack{$+5.7$\\$[-7.0,20.0]$\\$n=27$}
& \shortstack{$+40.2$\\$[11.5,78.3]$}\\
M / CREST--MVO
& \shortstack{$+23.3$\\$(0.1309)$}
& \shortstack{$-15.4$\\$[-21.8,-8.5]$\\$n=30$}
& \shortstack{$-54.4$\\$[-64.7,-42.1]$}\\
M / CREST--MMG-MPC
& \shortstack{$+30.0$\\$(0.0352)$}
& \shortstack{$-11.0$\\$[-19.1,-2.7]$\\$n=30$}
& \shortstack{$-42.7$\\$[-57.7,-23.9]$}\\
M / MVO--MMG-MPC
& \shortstack{$+6.7$\\$(0.6875)$}
& \shortstack{$+5.1$\\$[-5.2,15.7]$\\$n=30$}
& \shortstack{$+25.5$\\$[-0.6,56.8]$}\\
T / CREST--MVO
& \shortstack{$+26.7$\\$(0.0156)$}
& \shortstack{$-23.7$\\$[-33.4,-13.0]$\\$n=24$}
& \shortstack{$-68.2$\\$[-78.5,-54.9]$}\\
T / CREST--MMG-MPC
& \shortstack{$+33.3$\\$(0.0059)$}
& \shortstack{$-5.0$\\$[-11.8,2.1]$\\$n=27$}
& \shortstack{$-47.0$\\$[-60.6,-31.2]$}\\
T / MVO--MMG-MPC
& \shortstack{$+6.7$\\$(0.5000)$}
& \shortstack{$+27.5$\\$[13.8,43.4]$\\$n=27$}
& \shortstack{$+66.4$\\$[26.8,118.7]$}\\
\bottomrule
\end{tabularx}
\end{table}

\paragraph{Route deviation, tracking, and computation}
CREST's mean nominal-route RMSE is lower than both
baselines in every condition, with all six pointwise
comparison intervals excluding zero. These values include
intentional avoidance and failure-truncated histories;
they are neither reference-tracking errors nor comparisons
over a common duration. CREST's separate mean
reference-tracking RMSE is 21.2/21.6/22.0~m for N/M/T,
with peak error increasing from 80.3 to 108.7~m under
mismatch.

Table~\ref{tab:study4_timing} separates foreground timing
from background planning. MVO has the lowest foreground
quantiles. CREST's CPU95 is 25.8/34.2/30.4\% lower than
MMG-MPC's for N/M/T, with intervals excluding zero;
their CPU99 differences remain unresolved. Every
foreground cycle is below 2~s, but CREST background
jobs still exceed their planning deadlines. Short
control cycles therefore do not imply timely planning
or establish which delays contributed to collisions.

\begin{table}[!tbp]
\centering
\footnotesize
\setlength{\tabcolsep}{4pt}
\caption{Study~4 timing, 30 scenes per algorithm and
condition. Panel~A gives medians of per-run foreground
CPU95/99, the largest cycle, and counts exceeding 2~s.
Panel~B gives paired percentage changes relative to the
second algorithm [pointwise paired-bootstrap 95\%
intervals]. Panel~C reports CREST planning jobs, maximum
returned latency, and job-deadline misses. Foreground
wall times include propagation; background latency
overlaps execution and is not added to it.}
\label{tab:study4_timing}
\label{tab:study4_timing_comparison}
\begin{tabular}{@{}llrrrr@{}}
\toprule
\multicolumn{6}{@{}l}{\textit{A. Foreground execution (s)}}\\
Test & Method & CPU95 & CPU99 & CPU$_{\max}$ & Misses\\
\midrule
N & CREST   & 0.136 & 0.213 & 0.828 & 0\\
N & MVO     & 0.040 & 0.048 & 0.935 & 0\\
N & MMG-MPC & 0.184 & 0.208 & 0.341 & 0\\
M & CREST   & 0.122 & 0.199 & 0.736 & 0\\
M & MVO     & 0.041 & 0.052 & 0.098 & 0\\
M & MMG-MPC & 0.185 & 0.212 & 0.454 & 0\\
T & CREST   & 0.129 & 0.231 & 0.560 & 0\\
T & MVO     & 0.040 & 0.048 & 0.095 & 0\\
T & MMG-MPC & 0.185 & 0.210 & 0.496 & 0\\
\bottomrule
\end{tabular}

\par\smallskip
\begin{tabularx}{\linewidth}{
@{}>{\raggedright\arraybackslash}p{4.8cm}
*{2}{>{\centering\arraybackslash}X}@{}}
\toprule
\multicolumn{3}{@{}l}{
\textit{B. Paired foreground comparisons}}\\
Test / pair & CPU95 (\%) & CPU99 (\%)\\
\midrule
N / CREST--MVO
& $+242.3\;[178.3,312.3]$
& $+339.7\;[237.3,462.1]$\\
N / CREST--MMG-MPC
& $-25.8\;[-39.0,-10.0]$
& $+2.3\;[-22.0,31.6]$\\
N / MVO--MMG-MPC
& $-78.3\;[-79.0,-77.7]$
& $-76.7\;[-78.3,-75.5]$\\
M / CREST--MVO
& $+199.1\;[121.9,259.7]$
& $+284.7\;[191.9,433.2]$\\
M / CREST--MMG-MPC
& $-34.2\;[-51.0,-21.6]$
& $-6.2\;[-26.8,30.9]$\\
M / MVO--MMG-MPC
& $-78.0\;[-78.5,-77.2]$
& $-75.6\;[-77.4,-73.5]$\\
T / CREST--MVO
& $+220.8\;[178.0,321.4]$
& $+379.9\;[248.5,486.5]$\\
T / CREST--MMG-MPC
& $-30.4\;[-39.4,-10.8]$
& $+9.9\;[-21.5,34.0]$\\
T / MVO--MMG-MPC
& $-78.3\;[-79.2,-77.5]$
& $-77.1\;[-78.5,-75.8]$\\
\bottomrule
\end{tabularx}

\par\smallskip
\begin{tabular}{@{}lrrr@{}}
\toprule
\multicolumn{4}{@{}l}{\textit{C. CREST background planning}}\\
Test & Jobs & Maximum latency (s) & Deadline misses\\
\midrule
N & 381 & 32.144 & 38\\
M & 375 & 32.141 & 39\\
T & 396 & 32.129 & 32\\
\bottomrule
\end{tabular}
\end{table}

\subsection{Safety--efficiency trade-off and failure analysis}
\label{sec:safety_failure_analysis}
CREST's shorter conditional durations and smaller route
excursions accompany lower clearance reserves
(Tables~\ref{tab:clearance_quantiles}
and~\ref{tab:study4_clearance_comparison}). Its
collision-margin fifth percentiles are 5.8/12.4/$-0.3$~m
for N/M/T, versus 183.8/144.2/168.7~m for MMG-MPC.
Smaller route excursions are not shown to cause
collisions, and neither duration nor route RMSE offsets
a failed mission. Critical-clearance loss remains
distinct from collision.

MMG-MPC's repeated nonlinear prediction and current-state
selection may help accommodate transient dynamics,
whereas MVO's kinematic screen omits them. Domains,
objectives, and tuning also differ, preventing
attribution to one mechanism. Nominal model matching
favors MMG-MPC, but its collision-free performance under
the specified execution-only mismatch remains relevant
evidence.

\begin{table}[!tbp]
\centering
\footnotesize
\setlength{\tabcolsep}{4pt}
\caption{Study~4 paired differences in clearance quantiles,
expressed as percentages of ship length:
$100(\theta_A-\theta_B)/L_{pp}$, with $L_{pp}=320$~m
[pointwise paired-bootstrap 95\% intervals]. All 30
scenes are retained. Positive values indicate greater
first-algorithm clearance. This normalization
accommodates negative margins; fifth-percentile
estimates describe a sparsely sampled tail.}
\label{tab:study4_clearance_comparison}
\renewcommand{\arraystretch}{1.12}
\begin{tabularx}{\linewidth}{
@{}>{\raggedright\arraybackslash}p{2.8cm}
*{4}{>{\centering\arraybackslash}X}@{}}
\toprule
Test / pair
& \shortstack{Critical\\5th pct.}
& \shortstack{Critical\\median}
& \shortstack{Collision\\5th pct.}
& \shortstack{Collision\\median}\\
\midrule
\shortstack[l]{N / CREST\\vs. MVO}
& \shortstack{$-5.8$\\$[-32.7,9.4]$}
& \shortstack{$-45.1$\\$[-66.7,-9.8]$}
& \shortstack{$-6.1$\\$[-39.9,12.4]$}
& \shortstack{$-44.5$\\$[-74.5,-16.0]$}\\
\shortstack[l]{N / CREST\\vs. MMG-MPC}
& \shortstack{$-45.6$\\$[-58.9,-25.2]$}
& \shortstack{$-33.4$\\$[-46.1,-26.0]$}
& \shortstack{$-55.6$\\$[-70.5,-25.3]$}
& \shortstack{$-40.1$\\$[-57.1,-32.8]$}\\
\shortstack[l]{N / MVO\\vs. MMG-MPC}
& \shortstack{$-39.8$\\$[-55.9,-9.9]$}
& \shortstack{$+11.7$\\$[-24.1,30.3]$}
& \shortstack{$-49.5$\\$[-70.4,-9.6]$}
& \shortstack{$+4.4$\\$[-24.0,30.9]$}\\
\shortstack[l]{M / CREST\\vs. MVO}
& \shortstack{$-12.4$\\$[-36.5,8.8]$}
& \shortstack{$-20.0$\\$[-64.8,-6.0]$}
& \shortstack{$-16.1$\\$[-40.1,6.4]$}
& \shortstack{$-23.7$\\$[-70.7,-16.2]$}\\
\shortstack[l]{M / CREST\\vs. MMG-MPC}
& \shortstack{$-32.9$\\$[-57.3,-11.6]$}
& \shortstack{$-42.5$\\$[-54.1,-29.0]$}
& \shortstack{$-41.2$\\$[-65.2,-12.7]$}
& \shortstack{$-45.8$\\$[-61.2,-39.1]$}\\
\shortstack[l]{M / MVO\\vs. MMG-MPC}
& \shortstack{$-20.5$\\$[-58.4,15.1]$}
& \shortstack{$-22.5$\\$[-34.8,23.8]$}
& \shortstack{$-25.1$\\$[-61.5,14.5]$}
& \shortstack{$-22.1$\\$[-36.9,24.4]$}\\
\shortstack[l]{T / CREST\\vs. MVO}
& \shortstack{$-16.4$\\$[-47.9,0.0]$}
& \shortstack{$-53.8$\\$[-83.8,-32.9]$}
& \shortstack{$-20.6$\\$[-55.2,7.9]$}
& \shortstack{$-61.3$\\$[-85.3,-37.5]$}\\
\shortstack[l]{T / CREST\\vs. MMG-MPC}
& \shortstack{$-38.2$\\$[-59.6,-23.4]$}
& \shortstack{$-29.2$\\$[-44.3,-22.1]$}
& \shortstack{$-52.8$\\$[-72.2,-35.3]$}
& \shortstack{$-39.6$\\$[-50.8,-30.7]$}\\
\shortstack[l]{T / MVO\\vs. MMG-MPC}
& \shortstack{$-21.8$\\$[-56.8,14.5]$}
& \shortstack{$+24.5$\\$[3.4,49.5]$}
& \shortstack{$-32.3$\\$[-71.8,10.2]$}
& \shortstack{$+21.6$\\$[0.7,42.9]$}\\
\bottomrule
\end{tabularx}
\end{table}

\paragraph{Observed failure sequences}
Table~\ref{tab:collision_audit} retains all five CREST
collisions, including two nominal cases; unexpected
target turns therefore do not explain every failure.
The last accepted stabilization/hold continuations have
positive predicted reference collision margins, but
their full closed-loop responses were not simulated
during online planning. Reference clearance alone
does not establish clearance during nonlinear execution
or after traffic changes.

\begin{table}[!tbp]
\centering
\footnotesize
\setlength{\tabcolsep}{3pt}
\caption{All five CREST collisions in Study~4.
$t_c$: first contact; $m_c,m_q$: minimum executed
collision/critical margins; $t_a$: last reference
installation; $\widehat m_c$: its predicted reference
collision margin; $N_s$: internal continuation-stage
expirations; $N_d$: whole-job deadline misses.
Times are in seconds and margins in meters.
No run misses the 2~s foreground deadline.}
\label{tab:collision_audit}
\begin{tabular}{@{}llrrrrrrr@{}}
\toprule
Seed & Test & $t_c$ & $m_c$ & $m_q$ & $t_a$
     & $\widehat m_c$ & $N_s$ & $N_d$\\
\midrule
1011 & T & 386.2 & -0.491 & -79.5 & 190 & 139.0 & 7 & 1\\
1012 & N & 426.4 & -0.942 & -83.7 & 320 & 27.8  & 8 & 3\\
1012 & T & 427.2 & -0.538 & -79.0 & 344 & 32.6  & 5 & 2\\
1016 & N & 411.6 & -0.030 & -85.2 & 348 & 36.2  & 6 & 0\\
1016 & T & 408.8 & -0.103 & -90.5 & 348 & 39.1  & 7 & 0\\
\bottomrule
\end{tabular}
\end{table}

Seed~1011 detects the target turn and requests planning
at 300~s but installs no reference after 190~s. Its first
post-change search fails in approximately 10.0~s within
a 22.5~s planning time budget; later attempts expire
internally or reject obsolete first-release geometry.
Seed~1012 installs post-change continuations before
encountering similar replacement failures. Seed~1016
experiences stage expiration at 290~s, before the target
turn, without a whole-job deadline miss in either failed
condition. Across these five condition--seed pairs, MVO
reaches four goals and MMG-MPC five, with neither recording
collision or critical-clearance loss; this outcome-selected
subset is descriptive.

\paragraph{Implications for continuation planning}
Failed-run foreground maxima are 0.434--0.509~s.
Internal stage expiration can nevertheless prevent a
critical-tier search from reaching collision fallback,
even without a whole-job deadline miss. Together with
geometric/timed rejection and reference--execution
mismatch, this accounts for unsuccessful replacement
attempts; it does not establish that additional
computation would prevent collision, that every rejected
starboard maneuver was infeasible, or that collision
was unavoidable. Neither CREST nor CREST+ provides a
guaranteed bound on executed clearance. Further allowance
calibration, forecast-uncertainty assessment, and repeated
controlled-load trials are needed; broader uncertainty
could affect all methods without implying a reversal
of their ranking. Study~5 evaluates the combined CREST+
corrections on the complete scene set, retaining
residual failures.

\subsection{Study 5: CREST versus CREST+}
\label{sec:study5}
CREST+ contributes 90 new runs: one per scene and
condition for the 30 Study~4 scenes under nominal
execution (N), model mismatch (M), and target turns (T).
The 90 CREST controls are reused from Study~4. Scene
initialization values, seeded perturbations, vessel/domain parameters,
PWA settings, and common feedback agree. Both use
current-state constant-velocity forecasts without target
history or future replay; every outcome is retained.

Only CREST and CREST+ are
compared. Intervals use 10\,000 paired-bootstrap
resamples (base seed 320035); repeated conditions are
analyzed separately rather than treated as 90
independent scenes.

\paragraph{Completion, clearance, and route deviation}
Tables~\ref{tab:study5_outcomes}
and~\ref{tab:study5_comparison} report observed outcomes
and paired changes. CREST+ achieves 88 arrivals and
two collisions, versus 85 and five for CREST.
Every nominal and mismatch run arrives. All five
originally failed condition--seed pairs now arrive,
but target-turn seeds 1003 and 1007 collide.
Arrival/collision contrasts remain unresolved
(all adjusted $p=1.00$). Zero collisions in 30 runs
still has an 11.4\% Wilson upper 95\% bound.

Critical-clearance losses fall from 11/11/10 to 2/1/4
for N/M/T, with paired reductions supported under
nominal execution and mismatch, but not target turns.
All six intervals for median physical-margin increases
exclude zero. These gains preserve the original margin
definitions and coexist with residual critical losses
and collisions. Greater reserve also accompanies larger
nominal-route RMSE in every condition. Arrival time
increases on common successful pairs, with only the
mismatch interval excluding zero. Route RMSE includes
intentional avoidance and differing termination times;
neither it nor conditional duration offsets a failure.

\begin{table}[!tbp]
\centering
\footnotesize
\setlength{\tabcolsep}{3pt}
\caption{Study~5 observed outcomes, 30 scenes per column.
N/M/T: nominal/model mismatch/target turn. CREST controls
are reused from Study~4. Time includes collision-free
arrivals; route RMSE and physical margins retain all runs
through termination. Critical loss denotes nonpositive
critical margin and is distinct from collision.}
\label{tab:study5_outcomes}
\begin{tabularx}{\linewidth}{
@{}>{\raggedright\arraybackslash}p{3.9cm}
*{6}{>{\centering\arraybackslash}X}@{}}
\toprule
 & \multicolumn{3}{c}{CREST}
 & \multicolumn{3}{c}{CREST+}\\
Measure & N & M & T & N & M & T\\
\midrule
Arrivals
& 28 & 30 & 27 & 30 & 30 & 28\\
Collision runs
& 2 & 0 & 3 & 0 & 0 & 2\\
Critical-clearance loss
& 11 & 11 & 10 & 2 & 1 & 4\\
Mean arrival time (s)
& 1899.1 & 1834.3 & 1841.5 & 2008.9 & 2002.4 & 1981.5\\
Mean route RMSE (m)
& 481.9 & 425.5 & 368.4 & 1037.0 & 1022.8 & 965.5\\
Median critical margin (m)
& 27.2 & 14.7 & 46.0 & 210.0 & 200.2 & 189.5\\
5th pct. critical margin (m)
& -94.2 & -93.6 & -85.8 & 5.3 & 23.3 & -66.3\\
Minimum critical margin (m)
& -101.55 & -112.41 & -101.52 & -91.36 & -28.61 & -121.08\\
Median collision margin (m)
& 132.5 & 121.5 & 141.4 & 318.5 & 309.6 & 303.9\\
5th pct. collision margin (m)
& 5.8 & 12.4 & -0.3 & 133.4 & 130.3 & 25.7\\
Minimum collision margin (m)
& -0.94 & 7.06 & -0.54 & 31.26 & 102.53 & -0.99\\
Detected violations
& 1 & 2 & 2 & 2 & 8 & 5\\
\bottomrule
\end{tabularx}
\end{table}

\begin{table}[!tbp]
\centering
\footnotesize
\setlength{\tabcolsep}{4pt}
\caption{Study~5 paired changes, CREST+ relative to
CREST. Critical loss is a percentage-point difference
(pp), with exact McNemar $p$-values Holm-adjusted across
N/M/T. Time and route RMSE are relative percentages;
median margin changes are percentages of
$L_{pp}=320$~m. Brackets give pointwise paired-bootstrap
95\% intervals. Time uses $n$ common collision-free
arrivals; other rows use all 30 scenes. Arrival/collision
tests are summarized in the text.}
\label{tab:study5_comparison}
\renewcommand{\arraystretch}{1.1}
\begin{tabularx}{\linewidth}{
@{}>{\raggedright\arraybackslash}p{4.2cm}
*{3}{>{\centering\arraybackslash}X}@{}}
\toprule
Measure & N & M & T\\
\midrule
Critical-loss rate (pp)
& \shortstack{$-30.0$\\$(0.0234)$}
& \shortstack{$-33.3$\\$(0.0059)$}
& \shortstack{$-20.0$\\$(0.1094)$}\\
Mean arrival time (\%)
& \shortstack{$+5.6$\\$[-1.5,13.4]$\\$n=28$}
& \shortstack{$+9.2$\\$[2.7,16.2]$\\$n=30$}
& \shortstack{$+6.1$\\$[-0.4,13.3]$\\$n=25$}\\
Mean route RMSE (\%)
& \shortstack{$+115.2$\\$[49.9,213.4]$}
& \shortstack{$+140.4$\\$[71.5,229.7]$}
& \shortstack{$+162.1$\\$[81.6,273.4]$}\\
Median critical margin (\%$L_{pp}$)
& \shortstack{$+57.1$\\$[49.6,80.8]$}
& \shortstack{$+58.0$\\$[50.6,76.8]$}
& \shortstack{$+44.8$\\$[37.1,63.8]$}\\
Median collision margin (\%$L_{pp}$)
& \shortstack{$+58.1$\\$[46.1,79.6]$}
& \shortstack{$+58.8$\\$[51.7,78.0]$}
& \shortstack{$+50.8$\\$[43.9,67.4]$}\\
\bottomrule
\end{tabularx}
\end{table}

Reference-tracking RMSE is distinct from route deviation:
its N/M/T means increase from 21.2/21.6/22.0 to
44.4/43.1/41.1~m, with relative increases (pointwise
95\% intervals) of 109.5\% [71.5,156.6],
99.6\% [60.9,145.1], and 87.0\% [48.4,133.0].
Improved clearance therefore does not establish better
tracking or a better controller. CREST+ records 2/8/5
detected violations and 42/34/39 unassessed episodes;
greater clearance does not establish COLREG compliance.

\paragraph{Computation and planning workload}
Table~\ref{tab:study5_timing} shows substantially more
planning jobs and returned-worker compute for CREST+,
despite lower median CPU95; every CPU99 contrast
includes zero. All foreground cycles remain below
2~s, with a CREST+ maximum of 1.077~s. Maximum planning
latencies are 30.179/30.163/30.157~s for N/M/T, with
41/40/58 job-deadline misses and 70/62/93 rejected
installations. Internal stage expiration and geometric
rejection can also prevent replacement without a
whole-job miss. Planning overlaps control, so their
maxima are not added; the execution differences noted
above prevent attributing lower foreground times
solely to the algorithm.

\begin{table}[!tbp]
\centering
\footnotesize
\setlength{\tabcolsep}{4pt}
\caption{Study~5 timing and workload. Panel~A:
medians of per-run foreground CPU95/99, largest cycle,
total planning jobs, and mean summed returned-worker
compute per run ($W$). Panel~B: paired relative changes
[pointwise 95\% bootstrap intervals]. All foreground
cycles meet 2~s. Worker compute excludes
canceled/unreturned jobs and overlaps foreground
execution; elapsed times are subject to the
comparability limitations described in the text.}
\label{tab:study5_timing}
\begin{tabular}{@{}llrrrrr@{}}
\toprule
\multicolumn{7}{@{}l}{A. Observed point estimates}\\
Method & Test & CPU95 (s) & CPU99 (s)
       & CPU$_{\max}$ (s) & Jobs & $W$ (s)\\
\midrule
CREST  & N & 0.136 & 0.213 & 0.828 & 381  & 60.9\\
CREST  & M & 0.122 & 0.199 & 0.736 & 375  & 65.2\\
CREST  & T & 0.129 & 0.231 & 0.560 & 396  & 64.5\\
CREST+ & N & 0.082 & 0.224 & 1.077 & 2154 & 463.6\\
CREST+ & M & 0.075 & 0.195 & 0.478 & 2065 & 433.3\\
CREST+ & T & 0.076 & 0.235 & 0.418 & 2003 & 473.2\\
\bottomrule
\end{tabular}

\par\vspace{5pt}
\renewcommand{\arraystretch}{1.08}
\begin{tabularx}{\linewidth}{
@{}>{\raggedright\arraybackslash}p{4.2cm}
*{3}{>{\centering\arraybackslash}X}@{}}
\toprule
\multicolumn{4}{@{}l}{
B. CREST+ relative to CREST (\%)}\\
Measure & N & M & T\\
\midrule
Median per-run CPU95
& \shortstack{$-40.2$\\$[-51.1,-21.1]$}
& \shortstack{$-38.5$\\$[-48.4,-16.8]$}
& \shortstack{$-41.1$\\$[-54.8,-25.0]$}\\
Median per-run CPU99
& \shortstack{$+5.5$\\$[-28.8,42.8]$}
& \shortstack{$-1.9$\\$[-35.0,42.1]$}
& \shortstack{$+1.9$\\$[-38.2,47.3]$}\\
Mean planning-job count
& \shortstack{$+465.4$\\$[373.1,585.5]$}
& \shortstack{$+450.7$\\$[336.9,609.1]$}
& \shortstack{$+405.8$\\$[310.9,541.0]$}\\
Mean returned-worker compute
& \shortstack{$+661.5$\\$[493.7,927.7]$}
& \shortstack{$+564.5$\\$[406.3,824.8]$}
& \shortstack{$+634.2$\\$[456.5,908.5]$}\\
\bottomrule
\end{tabularx}
\end{table}

\paragraph{Remaining continuation failures}
Both collisions occur during recovery. Seed~1003
contacts H3 at 638.4~s
($m_{\rm coll}^{\min}=-0.061$~m). Its last reference,
installed at 424~s, has forecast validity ending at
493.1~s. H3's curved motion departs from the
constant-velocity forecast; candidates returned at
460 and 492~s fail handoff tolerances because the
measured OS state has moved outside their admissible
entry conditions. Later searches find no acceptable
successor.

Seed~1007 contacts H1 at 1063.0~s
($m_{\rm coll}^{\min}=-0.990$~m), following a
collision-fallback recovery installed at 804~s with
validity ending at 857.1~s. At 834~s, predicted and
executed headings are $-47.8^\circ$ and $-59.4^\circ$:
the turn lags the accepted PWA prediction despite
approximately $35^\circ$ rudder saturation.
A replacement evaluated from 806~s predicts 86.6~m
collision clearance but fails the 103.1~m reserve
requirement; subsequent searches also fail.
Positive predicted clearance alone does not
establish safe execution.

In both cases, ordinary replanning continues, but the
additional successor-repair search excludes complete
recovery-to-goal references because it applies only
to finite continuations. Both runs reduce speed
without installing a successor before contact.
Their foreground maxima of 0.400/0.392~s exclude
a 2~s foreground overrun as the observed mechanism,
although planning latency contributes to handoff
difficulties. The findings motivate extending repair
to threatened recovery references and checking entry
from current yaw, actuator, and controller states,
while preserving critical-clearance priority and
collision fallback. These changes require testing because
the failures do not demonstrate unavoidable collision.

\section{Conclusions}
\label{sec:conclusions}
CREST coordinates persistent encounter management,
asynchronous geometry--speed planning, and common-gain
tracking for collision avoidance and route recovery.
Its architecture connects dimensionless maneuver
templates, physical release conditions, and current-state
activation checks with continuous monitoring and feedback.
Planning is triggered by relevant encounter changes or
loss of reference viability, allowing an accepted maneuver
to continue while a replacement is evaluated. This
separation supports coordinated avoidance and recovery
without requiring a complete planning search at every
control update.

Canonical cases show close PWA--MMG agreement and shorter
passages, but smaller critical reserves than both
baselines. Study~2 identifies a conditional duration
benefit over MVO and an unresolved contrast against
MMG-MPC; one collision and nine critical-clearance losses
preclude a claim of safety superiority. Study~3 supports
event-driven planning requests: periodic requests require
4.8 times as many planning jobs, while fixed design speed
shortens successful missions but incurs four collisions.
These findings emphasize the importance of coordinating
planning requests and speed selection rather than
assessing efficiency solely through successful-run
arrival times.

The original robustness tests record five CREST
collisions and none for MMG-MPC. Matched nominal dynamics
favor the latter's predictions, but its collision-free
outcomes under the specified execution-model mismatch
remain substantive evidence. CREST failures involve
unsuccessful continuations, internal planning time
allocations, and discrepancies between reference
predictions and executed motion. Whole-job deadline
misses alone do not explain collision: a search can
terminate within its overall deadline without producing
an acceptable successor, and positive reference clearance
does not guarantee clearance during nonlinear execution.

CREST+ adds continuity-aware clearance allowances,
controlled-response admission, forecast-validity checks,
and protected continuation search while retaining
critical-clearance priority and collision-clearance
fallback. Its 90-run evaluation achieves 88 arrivals,
including every nominal and mismatch mission, versus
85 for the reused CREST controls. Critical-clearance
losses decrease from 32 to 7, and median physical
critical and collision margins increase in every
condition. However, two target-turn collisions remain,
and arrival/collision differences are not statistically
resolved. Greater reserve accompanies larger route
excursions, poorer reference tracking, and substantially
more background planning. The extension therefore
improves observed clearance through revised planning
and admission, rather than demonstrating improved
controller accuracy or uniformly lower computational cost.

Foreground timing and background planning workload must
be assessed separately. Short control cycles coexist
with delayed or unsuccessful planning, and overlapping
job latencies are not measures of total CPU service time.
The experiments establish neither hard real-time
execution nor guaranteed safety. Deployment on a hard real-time platform
would require bounded execution times, controlled
scheduling, and explicit handling of missed planning
deadlines and expired forecasts.

Future development should broaden the maneuver family
and extend successor repair to threatened complete
recovery references, with entry checks that retain
current yaw, actuator, and controller states.
Calibrated uncertainty allowances and forecast-validity
assessment should accompany these extensions. Future work should include testing in a high-fidelity
bridge simulator under realistic vessel dynamics,
sensing uncertainty, and changing traffic conditions.
These tests, followed by vessel trials, would assess
whether the observed clearance gains persist under
operational uncertainty.

\section*{Supplementary material}
The CREST software, including the user interface and tutorial,
is available at \url{https://doi.org/10.5281/zenodo.24135563}.

\section*{CRediT authorship contribution statement}
Miguel Pedro Silva: Conceptualization; Methodology; Software; Validation; Formal analysis; Investigation; Data curation; Visualization; Writing -- original draft; Writing -- review and editing.

\section*{Funding}
This research did not receive any specific grant from funding agencies in the public, commercial, or not-for-profit sectors.

\section*{Declaration of competing interest}
The author declares that he has no known competing financial interests or personal relationships that could have appeared to influence the work reported in this paper.

\bibliographystyle{elsarticle-harv}
\bibliography{CREST_biblio}
\end{document}